\documentclass[preprintnumbers,floatfix,letterpaper,aps,prd,nofootinbib,onecolumn]{revtex4-2}
\usepackage{amsmath,amsfonts,amssymb,latexsym,mathrsfs,mathcomp}
\usepackage{graphicx,graphics,epsfig,epstopdf,epsf,subfigure}
\usepackage{bm,mathbbol,slashed,simplewick}
\usepackage{xcolor,color,diagbox,makeidx,array}
\usepackage{multirow,makecell,dcolumn}
\usepackage[colorlinks,linkcolor=blue,anchorcolor=blue,citecolor=blue,urlcolor=blue]{hyperref}

\newcommand{\bq}{\begin{equation}}
	\newcommand{\eq}{\end{equation}}
\newcommand{\bqn}{\begin{eqnarray}}
	\newcommand{\eqn}{\end{eqnarray}}
\newcommand{\nb}{\nonumber}
\newcommand{\lb}{\label}
\newcommand{\f}{\frac} 

\newcommand{\tx}{\text}

\begin{document}
	
	\title{Probing static Sen black holes with extreme mass-ratio inspirals}

	\author{Sen Yang${}^{a}$}
	\email{yangs@lzit.edu.cn, Corresponding author}

\author{Yu-Peng Zhang${}^{b, c}$}
\email{zhangyupeng@lzu.edu.cn}

\author{Yu-Qiang Liu${}^{a}$}
\email{liuyq@lzit.edu.cn}

\author{Yu-Xiao Liu${}^{b, c}$}
\email{liuyx@lzu.edu.cn, Corresponding author}

\affiliation{
	${}^{a}$ Department of Basic Courses, \\
	Lanzhou Institute of Technology, Lanzhou 730050, China\\
	${}^{b}$ Lanzhou Center for Theoretical Physics, \\
	Key Laboratory of Theoretical Physics of Gansu Province,\\
	Key Laboratory for Quantum Theory and Applications of MoE,\\
	Gansu Provincial Research Center for Basic Disciplines of Quantum Physics\\
	Lanzhou University, Lanzhou 730000, China\\
	${}^{c}$ Institute of Theoretical Physics $\&$ Research Center of Gravitation,\\
	School of Physical Science and Technology,\\Lanzhou University, Lanzhou 730000, China\\}
\date{\today}

\begin{abstract}

Extreme mass-ratio inspirals are among the most promising gravitational-wave sources for mapping the strong-field spacetime geometry of massive compact objects. In this work, we investigate the prospects for probing static Sen black holes with future space-based gravitational-wave observations. By extending the augmented analytic kludge to this spacetime, we model the radiation-reaction-driven evolution of an equatorial eccentric orbit and construct the corresponding gravitational waveforms. We analyze how the charge parameter $Q^2$ modifies the orbital evolution and the waveform phasing relative to the Schwarzschild case. We find that a nonzero charge slows the inspiral and imprints a secular phase lag on the waveform. We then assess the measurement precision of $Q^2$ with two complementary approaches: a waveform mismatch analysis and a Fisher information matrix analysis. The mismatch analysis shows that Sen and Schwarzschild signals can be distinguished once $Q^2/M^2$ exceeds a few times $10^{-4}$, whereas the Fisher matrix yields $\sigma(Q^2/M^2)\simeq 2.9\times 10^{-5}$. Our results demonstrate that space-based gravitational-wave astronomy provides a powerful tool for testing string-inspired black-hole spacetimes.

\end{abstract}


\maketitle

\section{Introduction}
\label{Introduction}
\renewcommand{\theequation}{1.\arabic{equation}}
\setcounter{equation}{0}

The first direct detections by the LIGO and Virgo collaborations confirmed the existence of binary black hole mergers and marked the beginning of GW astronomy \cite{Abbott:2016}. Gravitational waves (GWs) provide a unique probe of gravity in the strong-field and highly dynamical regime \cite{LIGOScientific:2016lio}. Subsequent observations have provided increasingly stringent tests of general relativity (GR) and have found no significant evidence for deviations from its predictions in the observed compact binary signals \cite{LIGOScientific:2019fpa,LIGOScientific:2020tif,LIGOScientific:2021sio,LIGOScientific:2026qni,LIGOScientific:2026fcf, LIGOScientific:2026wpt, LIGOScientific:2026oim}. However, ground-based detectors are limited by seismic and gravity-gradient noise, restricting their sensitivity to frequencies above approximately $10$ Hz. Future space-based GW observatories, including the Laser Interferometer Space Antenna (LISA) \cite{AmaroSeoane:2017,Amaro-Seoane:2012aqc}, Taiji \cite{Hu:2017}, TianQin \cite{TianQin:2015yph,Fan:2020}, and DECIGO \cite{Musha:2017usi}, will extend GW observations to the millihertz frequency band. This frequency range is expected to contain a rich population of Galactic and extragalactic sources and will provide access to astrophysical phenomena that are largely inaccessible to ground-based detectors \cite{GWSTQLISA}. In particular, space-based GW observations will offer new opportunities to test GR in the strong-field regime and to explore fundamental aspects of gravity with unprecedented precision \cite{AmaroSeoane:2023,Barausse:2020rsu,LISA:2022kgy,Gair:2013}.

Among the various sources of low-frequency GWs, extreme mass-ratio inspirals (EMRIs) are particularly promising for probing the spacetime geometry of massive compact objects. An EMRI typically consists of a stellar-mass compact object orbiting a supermassive black hole, with a mass ratio of approximately $10^{-5}$ \cite{AmaroSeoane:2007,Babak:2017,Maggiore:2007ulw}. During the inspiral, the smaller body can complete approximately $10^4$--$10^5$ orbital cycles in the strong-field region before entering the plunge phase \cite{AmaroSeoane:2018,Hughes:2000ssa}. Consequently, even small deviations in the background spacetime can accumulate over many orbital cycles and produce measurable changes in the GW phase. The long duration and rich harmonic structure of EMRI signals therefore make them particularly sensitive to the multipolar structure of the central object. This sensitivity offers a powerful means of reconstructing the spacetime geometry and testing the predictions of GR in the vicinity of massive black holes \cite{Hughes:2000ssa,Cardenas-Avendano:2024}. The construction of accurate gravitational waveforms of EMRIs remains a challenging computational problem. An inspiral signal can last for months to years and contain millions of orbital cycles, making direct waveform generation based on fully relativistic black hole perturbation theory computationally demanding. The theoretical foundations of gravitational radiation from particles orbiting black holes were established through pioneering perturbative calculations \cite{Zerilli:1970wzz,Davis:1971gg,Davis:1972ud,Tanaka:1993pu}. Building on these developments, various approximate waveform models have been introduced to reduce the computational cost. Among them, the analytic kludge (AK) model and its augmented version provide computationally efficient descriptions of EMRI signals while retaining important features of their orbital evolution and phase accumulation \cite{Chua:2015,Chua:2017,Barack:2004,Babak:2007,Sopuerta:2011te,Liu:2020ghq}. The effective-one-body (EOB) formalism provides another approach by resumming the relativistic two-body dynamics and has also been applied to the modeling of compact binary inspirals \cite{Buonanno:1998gg,Taracchini:2013rva,Yunes:2009ef,Zhang:2021fgy}. These approximate frameworks are useful for exploring parameter-dependent waveform features and assessing the prospects for detecting deviations from GR~\cite{Xin:2019,Tan:2024,Fu:2024,Zi:2024jla,Yang:2024cnd,Liu:2024qci,Yang:2025esa,Jiang:2024cpe,Yang:2024lmj,Tu:2023xab}.

A fundamental question in black hole physics is whether astrophysical black holes satisfy the no-hair paradigm \cite{Israel:1967,Carter:1971,Hawking:1972,Robinson:1975}. In four-dimensional GR, stationary, asymptotically flat black holes in electrovacuum are uniquely characterized by their mass, angular momentum, and electric charge, with the remaining properties determined by these conserved quantities. This result follows from a series of black hole uniqueness theorems and provides a fundamental basis for the Kerr and Kerr-Newman descriptions of astrophysical black holes \cite{Chrusciel:2012}. A robust observational deviation from these predictions could indicate the presence of additional fields or new gravitational physics. The Reissner-Nordstr\"om solution describes a static, electrically charged black hole, whereas the Kerr-Newman solution generalizes it to include rotation. Both reduce to their uncharged counterparts, the Schwarzschild and Kerr solutions, respectively. In extensions of GR motivated by string theory and other effective field theories, however, black holes can also interact with additional scalar and vector fields. Examples include the dilaton black hole solutions \cite{Gibbons:1982,Gibbons:1988}, the Garfinkle-Horowitz-Strominger black hole \cite{Garfinkle:1991}, and black holes surrounded by matter in scalar-tensor theories \cite{Cardoso:2013fwa}. Such solutions can possess spacetime geometries that differ from the Kerr-Newman family, providing additional opportunities to test the no-hair paradigm and investigate the strong-field predictions of alternative theories~\cite{Collodel:2022,Xia:2025}.

The observational properties of black hole electric charge and additional fields remain poorly constrained. Although astrophysical black holes are generally expected to become nearly neutral through interactions with their surrounding plasma and the accretion of charged particles \cite{Gibbons:1975}, the presence of additional fields predicted by extensions of GR is not necessarily excluded by this argument. In particular, black holes arising from low-energy effective theories of string theory can possess nontrivial scalar and vector fields, which modify the spacetime geometry and potentially leave observable imprints on the motion of nearby compact objects. EMRIs provide a promising opportunity to investigate these effects because their long inspiral times and accumulated GW phases make them sensitive to small deviations in the background geometry. Previous studies have demonstrated that space-based detectors can probe additional black hole charges and deviations from the Kerr metric through EMRI observations \cite{Zhang:2023,Maselli:2022,Zhang:2024,Zi:2025lio,Barack:2006pq}. For instance, scalar charges as small as approximately $10^{-3}$ may be detectable through one-year observations with LISA \cite{Maselli:2022}. These results highlight the potential of EMRIs as probes of additional fields beyond the standard Kerr description. However, most existing investigations have focused on phenomenological deviations from the Kerr geometry or on a limited class of modified black hole solutions. A systematic assessment of the GW signatures and parameter-estimation prospects of black holes derived from well-motivated string theories is therefore of considerable interest.

Among string-inspired black hole solutions, the Sen black hole provides a particularly interesting framework for investigating the observable consequences of additional fields in the strong-gravity regime \cite{Sen:1992}. Derived from the low-energy effective theory of heterotic string theory, the Sen solution describes a rotating charged black hole coupled to dilaton and axion fields. Unlike the Kerr-Newman solution, its spacetime geometry reflects the nontrivial coupling between the gravitational, electromagnetic, and scalar sectors. The corresponding Kerr-Sen black hole has been investigated in various contexts, including black hole shadows and gravitational lensing \cite{Ghosh:2021}, quasinormal modes \cite{Wu:2022}, and periodic orbital motion \cite{Liu:2019}. However, understanding how the additional charge modifies the orbital dynamics and the resulting GW signals requires a systematic investigation of the inspiral process. In this respect, the nonrotating limit of the Kerr-Sen solution offers a useful starting point. The resulting static Sen black hole is spherically symmetric and is characterized by an additional charge parameter $Q$. Focusing on this limit allows us to isolate the effects of the additional charge on the orbital dynamics and GW phase evolution without introducing the further complications associated with black hole rotation. More importantly, it provides a controlled setting in which to investigate whether the deviations from the Schwarzschild geometry induced by the Sen charge can be identified through EMRI observations. Despite previous studies of the properties of Kerr-Sen black holes, the GW signatures and parameter-estimation prospects of EMRIs around the static Sen solution have not been systematically explored.

In this work, we investigate the prospects of probing static Sen black holes through eccentric EMRI observations. Our study aims to establish a connection between the additional charge of the central black hole, the resulting modifications of the orbital dynamics, and the observable features of the emitted GWs. We focus on eccentric inspirals because their orbital motion involves both radial and azimuthal degrees of freedom, leading to a rich harmonic structure in the GW signals. This provides complementary information about the background geometry and offers an opportunity to explore the effects of the Sen charge beyond those captured by circular-orbit analyses. To this end, we construct equatorial eccentric EMRI waveforms in the static Sen spacetime within the augmented analytic kludge (AAK) framework \cite{Barack:2004,Babak:2007,Chua:2015,Chua:2017}. We first derive the bound geodesic dynamics and the associated orbital frequencies, and then calculate the energy and angular momentum fluxes in the quadrupole approximation \cite{Peters:1963,Peters:1964} to obtain the radiation-reaction-driven orbital evolution. Based on these results, we construct the corresponding time-domain GW waveforms. We further investigate the measurability of the Sen charge parameter $Q^2$ using two complementary approaches. Specifically, waveform mismatch analysis~\cite{Lindblom:2008cm} is employed to quantify the distinguishability between the signals from the static Sen and Schwarzschild spacetimes, while the Fisher information matrix (FIM)~\cite{Vallisneri:2008} provides estimates of the measurement uncertainties and correlations among the source parameters. By combining these two approaches, we aim not only to identify the observable effects of the Sen charge but also to assess the extent to which this parameter can be constrained by future space-based GW observations.

This paper is organized as follows. In Sec.~\ref{sec2}, we derive the orbital frequencies of bound geodesics around the static Sen black hole. In Sec.~\ref{sec3}, we calculate the gravitational-wave fluxes in the quadrupole approximation and derive the evolution equations for the orbital parameters. In Sec.~\ref{sec4}, we construct the corresponding gravitational waveforms within the AAK framework. In Sec.~\ref{sec5}, we investigate the measurability of the Sen charge parameter using waveform mismatch analysis and the FIM. Finally, in Sec.~\ref{sec6}, we summarize our main results and discuss their implications. The Appendix presents a convergence analysis of the harmonic series employed in the waveform construction.

Throughout this paper, we adopt geometrized units with $G=c=1$ and the metric signature $(-,+,+,+)$. Greek indices run from 0 to 3.

\section{Bound Geodesic Motion Around a Static Sen Black Hole} 
\label{sec2}
\renewcommand{\theequation}{2.\arabic{equation}} 
\setcounter{equation}{0}

The Sen black hole is an exact charged solution of the low-energy effective action of heterotic string theory, in which gravity couples to a dilaton field, an axion field, and a $U(1)$ gauge field \cite{Sen:1992}. In the nonrotating limit, this solution becomes static and spherically symmetric, and it is characterized by two parameters, the mass and the charge. The line element of the static Sen black hole is 
\bqn\lb{metric}
ds^2 = -N(r)dt^2 + \frac{1}{N(r)}dr^2 + \left(1 + \frac{2b}{r}\right)r^2d\theta^2
+ \left(1 + \frac{2b}{r}\right)r^2\sin^2\theta  d\phi^2,
\eqn
where the lapse function $N(r)$ is
\bqn\lb{lapse}
N(r) = \left[1 - \frac{2(M - b)}{r}\right]\left(1 + \frac{2b}{r}\right)^{-1}.
\eqn
Here $M$ denotes the Arnowitt-Deser-Misner (ADM) mass, and the parameter $b$ quantifies the deviation from the Schwarzschild geometry. An event horizon exists only when $b < M$, and it is located at $r_{\text{H}} = 2(M-b)$. The parameter $b$ is determined by the electric charge $\tilde{Q}$ through $b = \tilde{Q}^2 / (2M)$, while the net charge is $Q = 2\tilde{Q}$. In the limit $Q \to 0$,  Eq.~\eqref{metric} reduces to the Schwarzschild metric. In geometric units, both $M$ and $Q$ have dimensions of length, so the departure from Schwarzschild is governed by the dimensionless ratio $Q^2/M^2$. We keep the symbol $Q$ dimensional in the analytic expressions below for clarity, but every numerical value of $Q^2$ quoted in the figures and in the parameter-estimation results denotes $Q^2/M^2$.

The EMRI system considered in this work consists of a compact object of mass $m = 10 M_\odot$ orbiting a supermassive static Sen black hole of mass $M = 10^6 M_\odot$ in the equatorial plane $(\theta = \pi/2)$. For this system, the mass ratio is $\eta = m/M = 10^{-5}$. The stellar-mass object is therefore pointlike on the scale over which the background varies. Consequently, in the absence of radiation, the small object follows a geodesic of the background spacetime. Using the standard Lagrangian formalism for geodesic motion~\cite{Misner:1973prb}, we obtain the following equations of motion for the small object:
\bqn\lb{geod}
\dot{t} &=& \frac{E}{m N(r)}, ~\\
\dot{r}^2 &=& \frac{E^2}{m^2} - N(r) \left(1 + \frac{L_z^2}{m^2 r^2 \left(1 + \frac{2b}{r} \right)} \right), ~\\
\dot{\phi} &=& \frac{L_z}{m r^2 \left(1 + \frac{2b}{r} \right)}, 
\eqn 
where the overdot denotes differentiation with respect to the proper time $\tau$.

Along a bound eccentric orbit, the radial coordinate oscillates between two turning points. To describe the radial motion, we parametrize it by the relativistic anomaly $\chi$ through~\cite{gravity-book} 
\bqn\lb{kepler}
r(\chi)=\frac{Mp}{1+e\cos\chi},
\eqn
where $p$ is the dimensionless semi-latus rectum and $e$ is the orbital eccentricity, with $0 \leq e < 1$. The anomaly 
$\chi$ increases monotonically along the orbit and advances by $2 \pi$ over one radial period. We take $\chi = 0$ at periastron and $\chi = \pi$ at apoastron. The corresponding turning points then follow from Eq.~\eqref{kepler}: the apoastron $r_a$ and periastron $r_p$ are
\bqn\lb{turn}
r_a = Mp/(1-e),~~r_p = Mp/(1+e).
\eqn

Having parametrized the radial motion by $p$ and $e$, we determine the orbital constants. A bound equatorial orbit has two degrees of freedom and is fully specified by the pair $(p,e)$. Consequently, the constants of motion depend only on $p$ and $e$, and are fixed by the two turning-point conditions $\dot{r}^2(r_p) = 0$ and $\dot{r}^2(r_a) = 0$. Expanding the exact solution in the charge and keeping all terms through order $Q^4$, we obtain the square of the specific orbital energy
\bqn\lb{energy}
\frac{E^2}{m^2}  &=& 
\frac{(p - 2 - 2e)(p -2 + 2e)}{(p - 3 - e^2)p} \nb\\
&& + \frac{ \bigl( e^4 p^2  + 28e^4+ 24e^2 p  + p^2 + 20  - 4e^6 - 12e^4 p - 2e^2 p^2 - 44e^2  - 12p  \bigr) Q^2}{8 M^2 (p - 3 - e^2)^2 p^2} \nb\\
&& + \frac{Q^4}{64 M^4 (p - 3 - e^2 )^3 p^3} \left[ e^6 p^3 + 48e^8  + 144e^6 p + 64e^4 p^2 + 3e^2 p^3 + 480e^4 + 336e^2 p + 32p^2 +112  \right. \nb \\
&& \qquad \left. - 12e^8 p - 16e^6 p^2 - 3e^4 p^3 - 256e^6  - 360e^4 p  - 80e^2 p^2 - p^3 - 384e^2 - 108p     \right],
\eqn
and the square of the specific orbital angular momentum
\bqn\lb{angular}
\frac{L_z^2}{m^2} &=&  \frac{ M^2 p^2}{p -3 - e^2 }  + \frac{ p ( e^2 p - 12e^2 - p -4) Q^2}{8(p -3 - e^2 )^2} \nb \\
&& + \frac{ \bigl(e^4 p^2 + 72e^4 + 64e^2 p + p^2 + 16p    - 8e^6   - 16e^4 p  - 2e^2 p^2 - 56e^2 -8 \bigr) Q^4}{64 M^2 (p -3 - e^2)^3}.
\eqn 
Here $E/m$ and $L_z/m$ are the orbital energy and angular momentum per unit mass, respectively. On the right-hand side of each expression, the first term is the Schwarzschild result and the remaining terms are the charge corrections~\cite{Cutler:1994pb}.  Equations~\eqref{energy} and \eqref{angular} reduce to the Schwarzschild results in the limit $Q \to 0$.

With the orbital constants fixed by $(p,e)$, we turn to the frequencies of the motion. A bound equatorial orbit is biperiodic and possesses two fundamental frequencies, both measured with respect to the coordinate time $t$. The radial frequency $\Omega_r$ is defined from the coordinate-time radial period $T_r$, whereas the azimuthal frequency $\Omega_\phi$ is defined from the azimuthal angle $\Delta_\phi$ accumulated during one radial period. These four quantities, evaluated at fixed $p$ and $e$, are given by
\bqn
T_r &=& \int^{2 \pi}_{0} \frac{dt}{d \chi} d\chi,\lb{freqs-1} ~\\ 
\Omega_r &=& \frac{2 \pi}{T_r}, \lb{freqs-2} ~\\
\Delta_\phi &=& \int^{2 \pi}_{0} \frac{d \phi}{d \chi} d\chi, \lb{freqs-3} ~\\
\Omega_\phi &=& \frac{\Delta_\phi}{T_r} \lb{freqs-4}
\eqn
The integrals in Eqs.~\eqref{freqs-1} and \eqref{freqs-3} admit a closed form in the weak-field limit
$p \gg 1$. Then, the two frequencies admit the asymptotic expansion
\bqn\lb{freqs-exp}
\Omega_r &=&
\frac{(1-e^2)^{3/2}}{M p^{3/2}}
-\frac{
	3(1-e^2)^{5/2}
	(16M^2+Q^2)
}
{16M^3 p^{5/2}}
+ \mathcal{O}(p^{-7/2}), \\
\Omega_\phi &=&
\frac{(1-e^2)^{3/2}}{M p^{3/2}}
+
\frac{
	(1-e^2)^{3/2}
	\left(
	48e^2M^2+3e^2Q^2-Q^2
	\right)
}
{16M^3 p^{5/2}} + \mathcal{O}(p^{-7/2}).
\eqn
In each expansion, the leading term is the Keplerian value and the next term is the first post-Newtonian correction. The charge parameter $Q^2$ enters both frequencies at this order. A nonzero charge therefore shifts the two frequencies away from their Schwarzschild values. Although these shifts are small at any instant, they may accumulate into a secular drift of the waveform phase over the many orbital cycles of the inspiral.

\section{Radiation Reaction and Orbital Evolution}
\label{sec3}
\renewcommand{\theequation}{3.\arabic{equation}} 
\setcounter{equation}{0}

The orbits derived in the previous section are geodesics. However, a real EMRI system emits gravitational waves. This emission drains energy and angular momentum from the orbit, and the back-reaction drives a slow inspiral. In this section, we compute the emitted radiation and follow the resulting orbital decay. We work in the quadrupole approximation \cite{Peters:1963,Peters:1964}. This framework treats the small object as a point mass moving along a bound geodesic and derives the radiation from the time derivatives of the mass quadrupole moment~\cite{Thorne:1980ru, Maggiore:2007ulw}.

The mass quadrupole moment of an EMRI system takes the form~\cite{Peters:1964}
\bqn\lb{quad-m}
\mathcal{M}^{ij} = \mu x^i x^j ,
\eqn
where $x^i$ denotes the position of the small object and 
\bqn\lb{mu}
\mu = m M /(m+M)
\eqn
is the reduced mass. The reduced mass combines the secondary mass $m$ and the central mass $M$ into the single quantity that characterizes the relative motion. For an EMRI, $m \ll M$, so the reduced mass simplifies to $\mu \simeq m$. Then, the radiation is sourced by the reduced quadrupole moment $\mathcal{Q}^{ij}$ of the binary, which is defined by 
\bqn\lb{quad}
\mathcal{Q}^{ij} = \mathcal{M}^{ij} - \frac{1}{3} \delta^{ij} \mathcal{M}_{kk} .
\eqn

The energy flux and the angular momentum flux radiated to infinity are
\bqn\lb{fluxes}
\left< \frac{d E}{d t} \right>_{\text{GW}} &=& \frac{1}{5} \left< \frac{d^3 {\mathcal{Q}}_{ij}}{dt^3} \frac{d^3 {\mathcal{Q}}^{ij}}{dt^3} \right> ,
\eqn
and
\bqn 
\left< \frac{d L_z}{d t}\right>_{\text{GW}} &=& \frac{2}{5} \epsilon^{ikl} \left< \frac{d^2 {\mathcal{Q}}_{ka}}{dt^2} \frac{d^3 {\mathcal{Q}}^{la}}{dt^3} \right> ,
\eqn 
respectively~\cite{Peters:1964, Thorne:1980ru, Maggiore:2007ulw}. Here, the angular brackets $\langle \cdots \rangle$ denote an average over one radial period. This averaging removes the rapid orbital oscillation and retains only the secular loss that drives the inspiral. For an equatorial orbit, the angular momentum vector points along the $z$ axis, so the angular momentum flux reduces to the single component shown above. Substituting the eccentric orbit of Eq.~\eqref{kepler} into Eq.~\eqref{fluxes} and performing the average over one radial period yields the energy flux
\bqn\lb{eflux}
\left< \frac{d E}{d t} \right>_{\text{GW}}
&=&
\frac{(1-e^2)^{3/2}
	\left(
	96+292e^2+37e^4
	\right) m^2}{15M^2p^5} + \frac{
	m^2(1-e^2)^{3/2}
}
{480M^4p^6}
\Big[ e^6(7752M^2+1337Q^2)
\nb \\
&&+2112e^5(8M^2+Q^2) +6e^4(13432M^2+2413Q^2) +7680e^3(8M^2+Q^2) \nb \\
&& +24e^2(1976M^2+249Q^2) +2496e(8M^2+Q^2)
-1152Q^2
\Big].
\eqn 
The same procedure gives the angular momentum flux
\bqn\lb{lflux}
\left< \frac{d L_z}{d t} \right>_{\text{GW}}
&=&
\frac{
	4(1-e^2)^{3/2}(8+7e^2) m^2
}
{5M p^{7/2}} + \frac{
	m^2(1-e^2)^{3/2}
}
{480M^3p^{9/2}}
\Big[144e^5(8M^2+Q^2) + 3e^4(5080M^2+811Q^2) \nb \\
&&+2576e^3(8M^2+Q^2) +48e^2(596M^2+91Q^2)   +2016e(8M^2+Q^2) -960Q^2
\Big].
\eqn
On the right-hand side of both Eq.~\eqref{eflux} and Eq.~\eqref{lflux}, the leading terms are the Newtonian quadrupole results~\cite{Peters:1963,Peters:1964}, while the subleading terms carry the first post-Newtonian correction and the charge correction.

The radiated energy and angular momentum are drawn from the orbit itself. The fluxes must therefore balance the rate at which the orbital constants decrease,
\bqn\lb{balance}
\left< \frac{d E}{d t} \right>_{\text{GW}} = -   \frac{d E}{d t},~~~~\left< \frac{d L_z}{d t} \right>_{\text{GW}} = -   \frac{d L_z}{d t}.
\eqn
The constants $E$ and $L_z$ are fixed by the semi-latus rectum $p$ and orbital eccentricity $e$ through Eqs.~\eqref{energy} and  \eqref{angular}, so the chain rule gives
\bqn\lb{chain}
-\left< \frac{d E}{d t} \right>_{\text{GW}} 
&=&
\frac{\partial E}{\partial p}\frac{dp}{dt}
+
\frac{\partial E}{\partial e}\frac{de}{dt}, \lb{chain-1} \\
-\left< \frac{d L_z}{d t} \right>_{\text{GW}}
&=&
\frac{\partial L_z}{\partial p}\frac{dp}{dt}
+
\frac{\partial L_z}{\partial e}\frac{de}{dt}. \lb{chain-2}
\eqn
Equations~\eqref{chain-1} and ~\eqref{chain-2} form a linear system for the two unknowns $dp/dt$ and $de/dt$. Solving this system yields the evolution equations for the semi-latus rectum $p$ and orbital eccentricity $e$
\bqn\lb{dpdt}
\frac{dp}{dt}
=
\frac{
	2(p- 3 -e^2)^{1/2}
}
{m \left[(p-6)^2 - 4e^2\right]
}
\Big[ (p-4)^2
\frac{1}{M}\frac{d L_z}{d t}
-p^{3/2}
\sqrt{(p-2)^2 - 4e^2} \frac{d E}{d t} 
\Big],
\eqn
and
\bqn\lb{dedt}
\frac{de}{dt}
=
\frac{
	(p- 3 -e^2)^{1/2}
}
{m e p \left[(p-6)^2 - 4e^2\right]
}
\Big[ 
p^{3/2} (p -6 -2e^2)
\sqrt{(p-2)^2 - 4e^2} \frac{d E}{d t} 
-(1-e^2) (p^2 -8p +4e^2 +12) 
\frac{1}{M}\frac{d L_z}{d t}
\Big].
\eqn

\begin{figure}[!t]
	\centering
	{\includegraphics[scale =0.28]{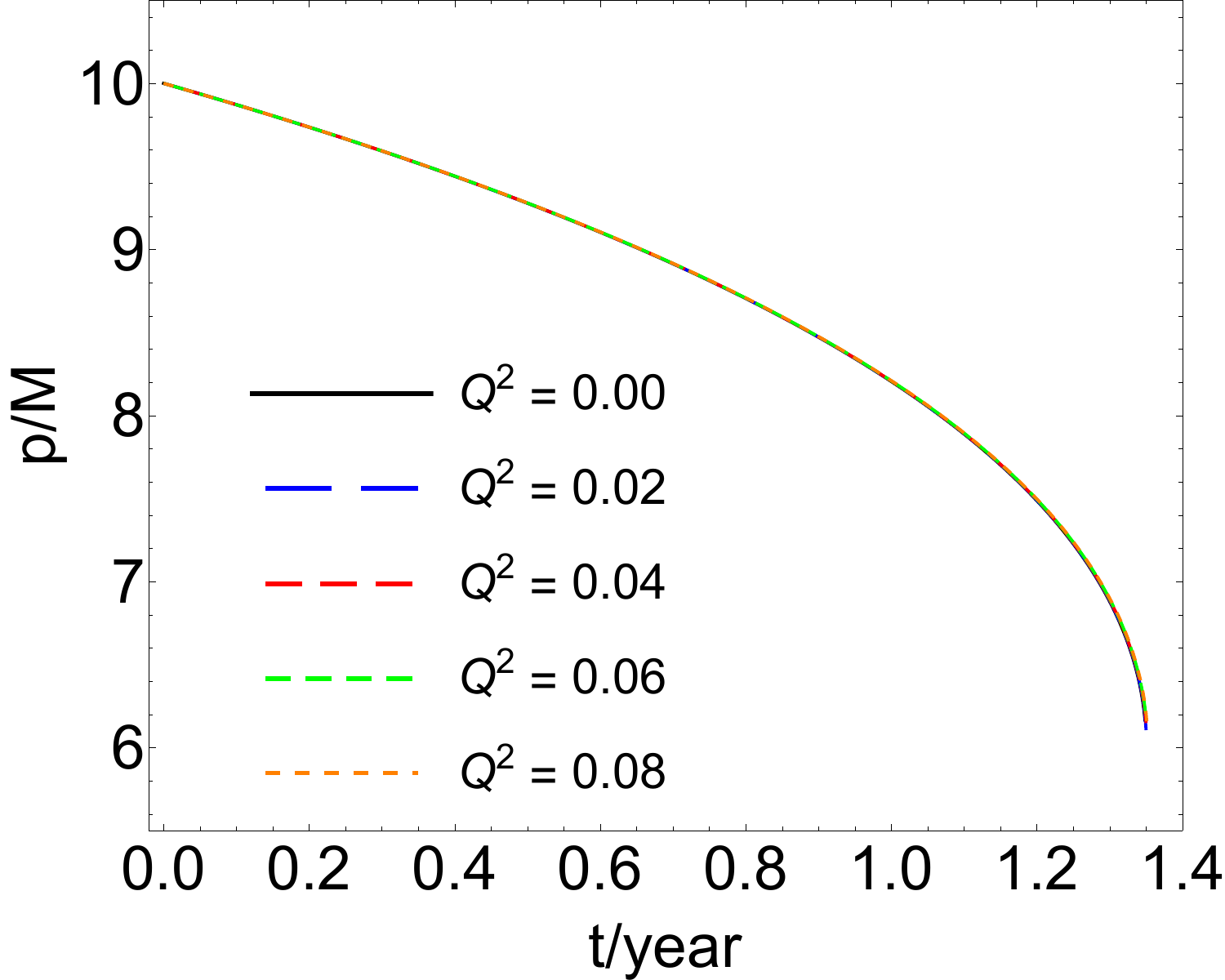}}
	\hspace{5mm}
	\vspace{2mm}
	{\includegraphics[scale =0.28]{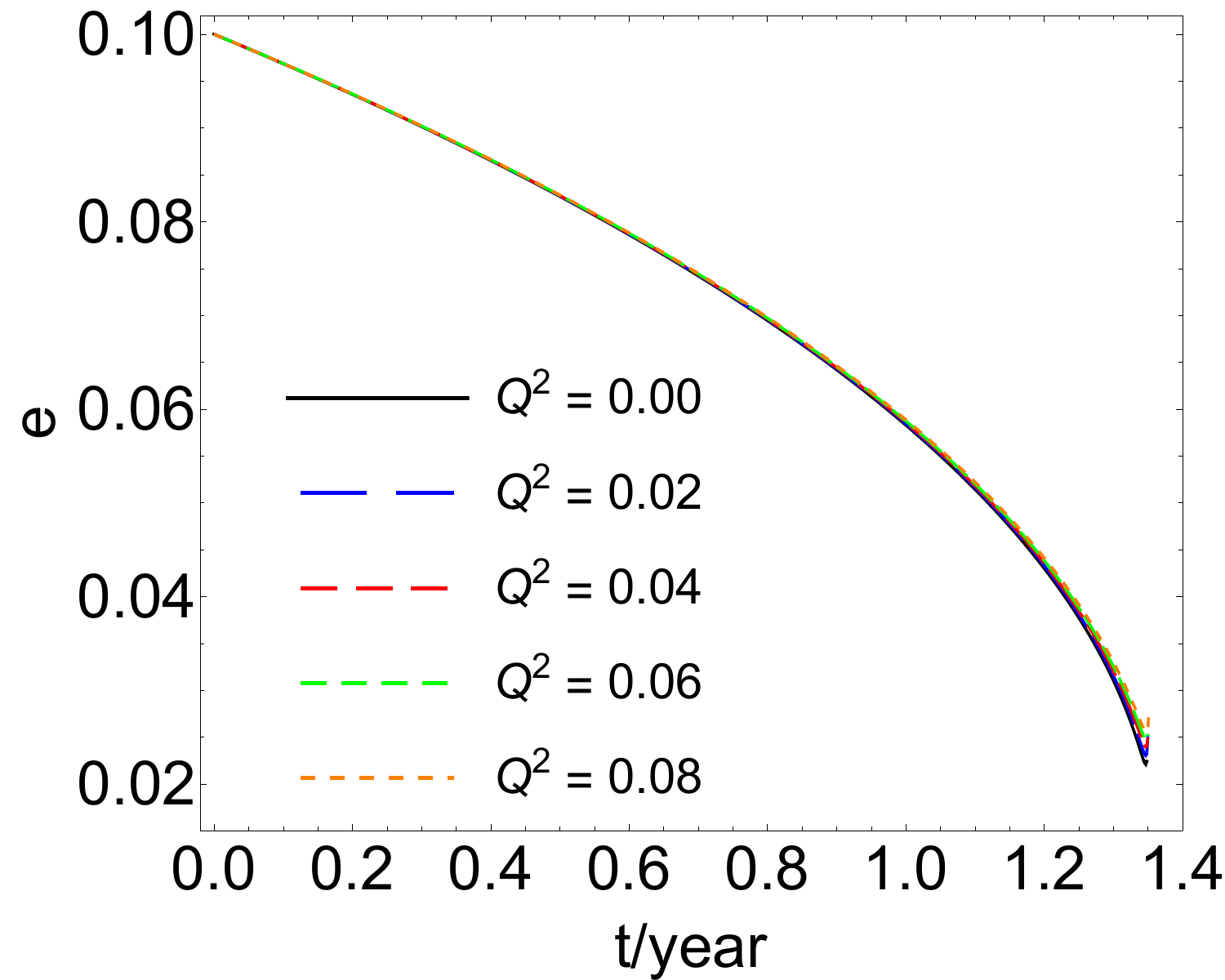}}
	{\includegraphics[scale =0.28]{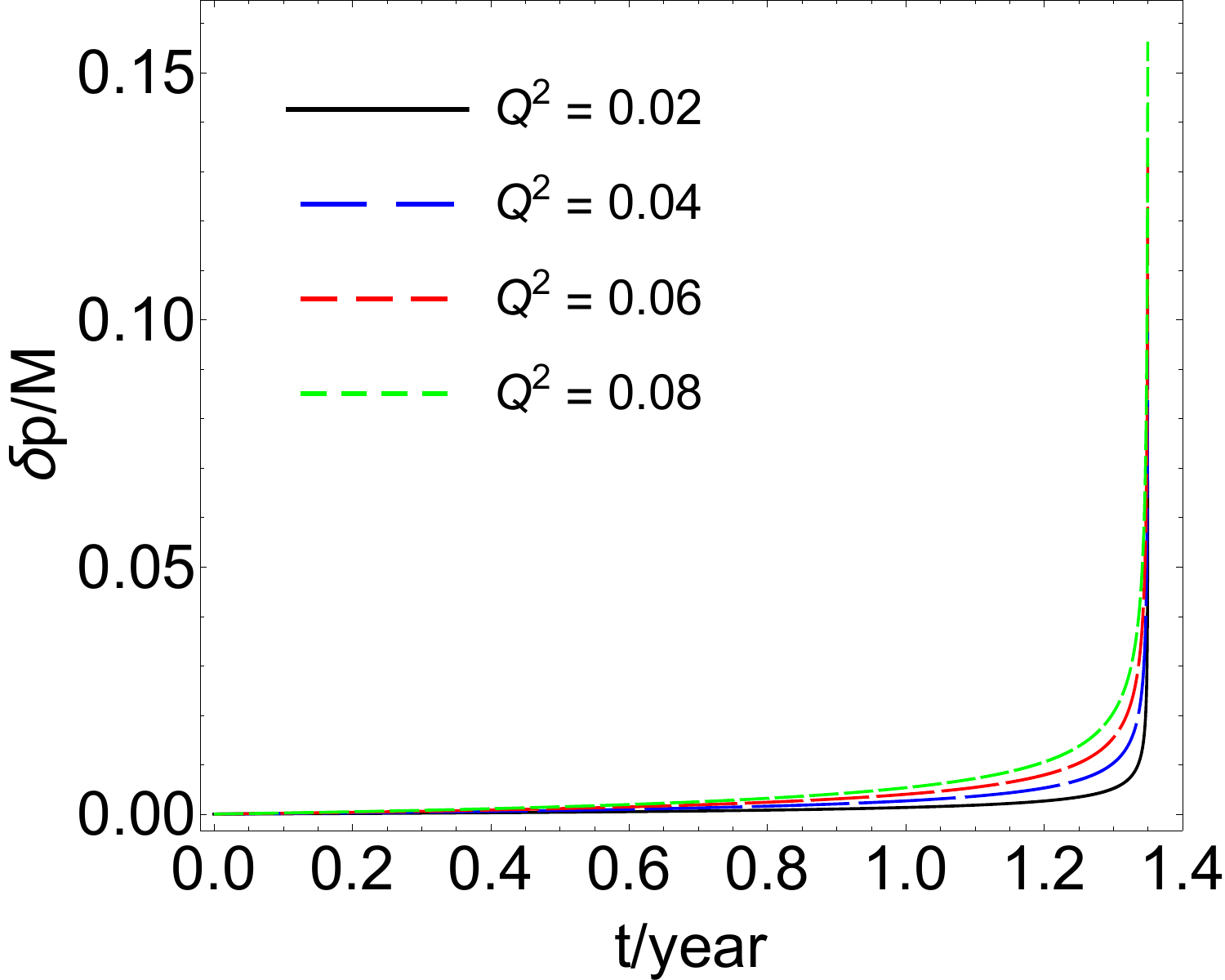}}
	\hspace{5mm}
	{\includegraphics[scale =0.28]{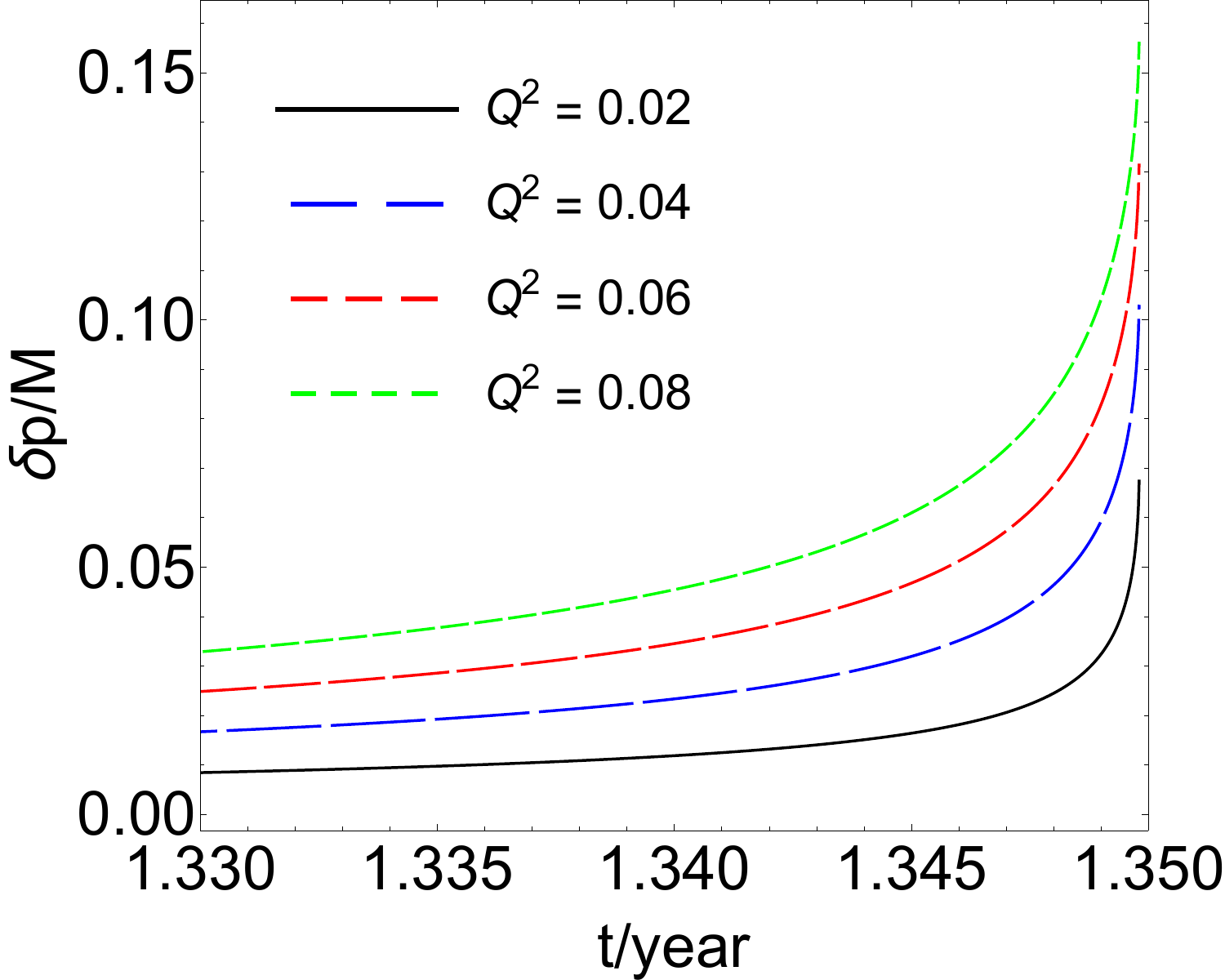}}
	{\includegraphics[scale =0.28]{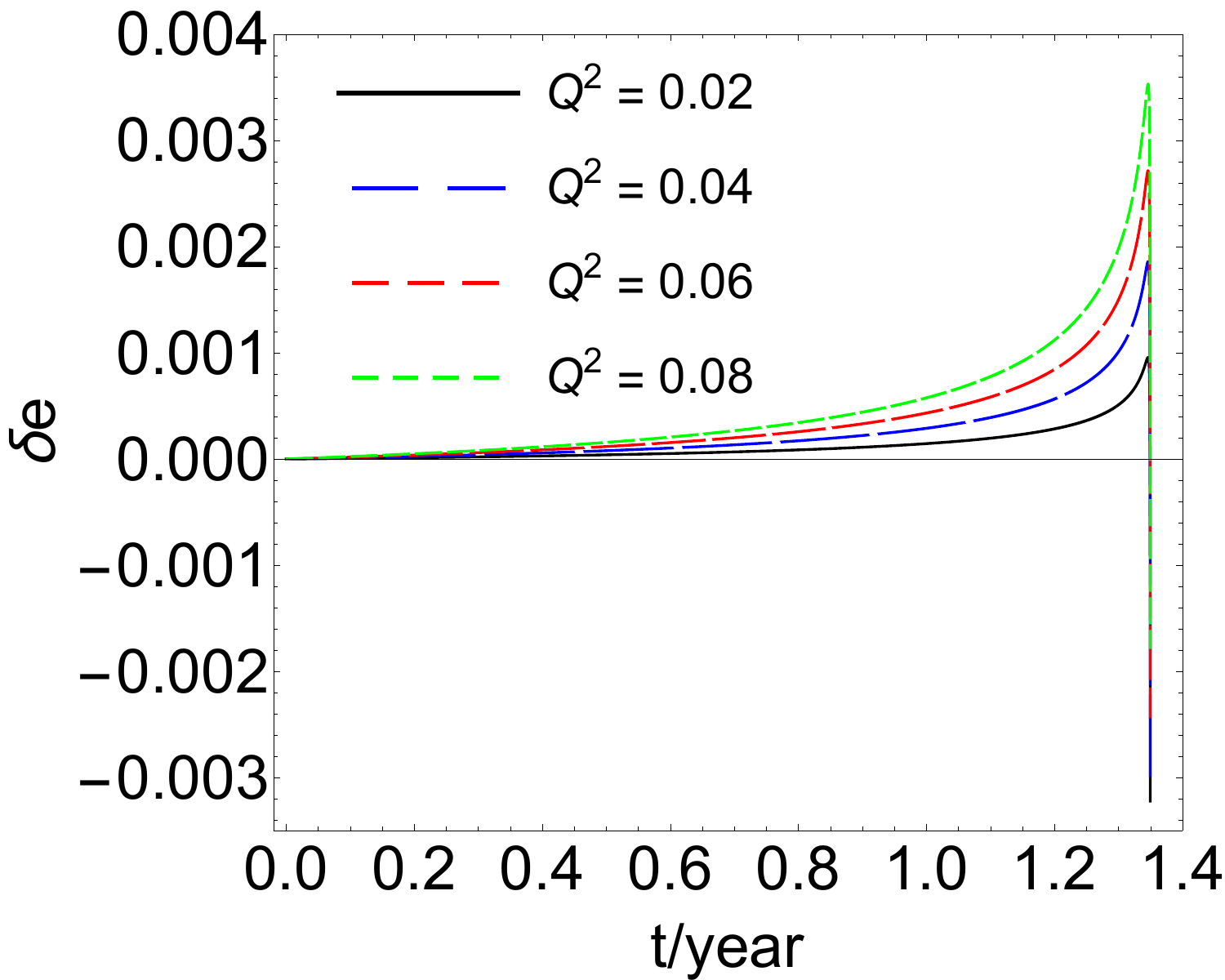}}
	\hspace{5mm}
	{\includegraphics[scale =0.28]{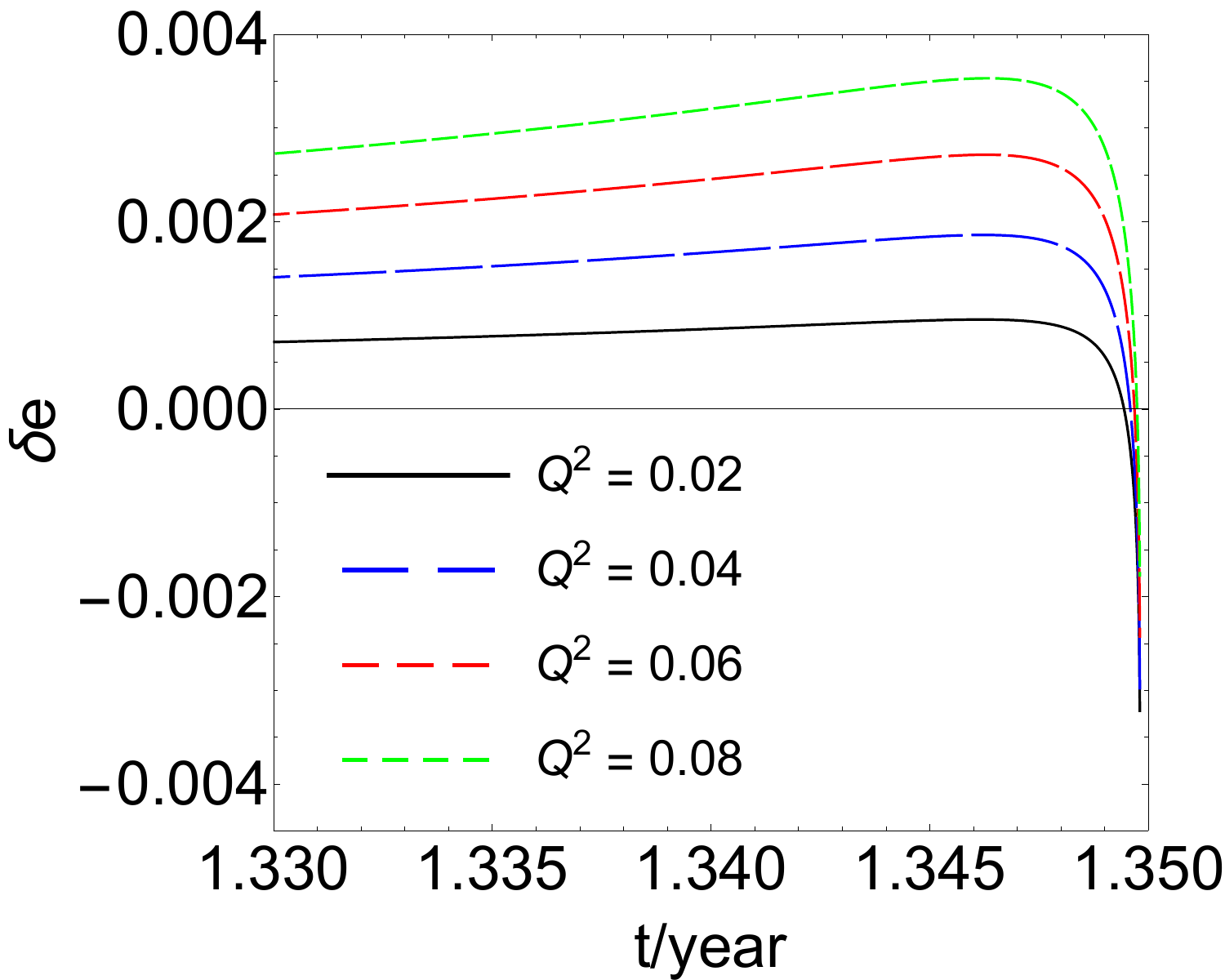}}
	\caption{The orbital evolution under radiation reaction for a small object of mass $m = 10 M_\odot$ orbiting in the equatorial plane around a supermassive static Sen black hole of mass $M = 10^6 M_\odot$, with initial semi-latus rectum $p_0=10M$ and eccentricity $e_0=0.1$. Top row: the semi-latus rectum $p$ (left) and the eccentricity $e$ (right) as functions of time. Middle and bottom rows: the differences $\delta p $ and $\delta e $ relative to the Schwarzschild orbit, shown over the full observation (left) and magnified at the final stage (right).}
	\label{plot-pe-e1}
\end{figure}

\begin{figure}[!t]
	\centering
	{\includegraphics[scale =0.28]{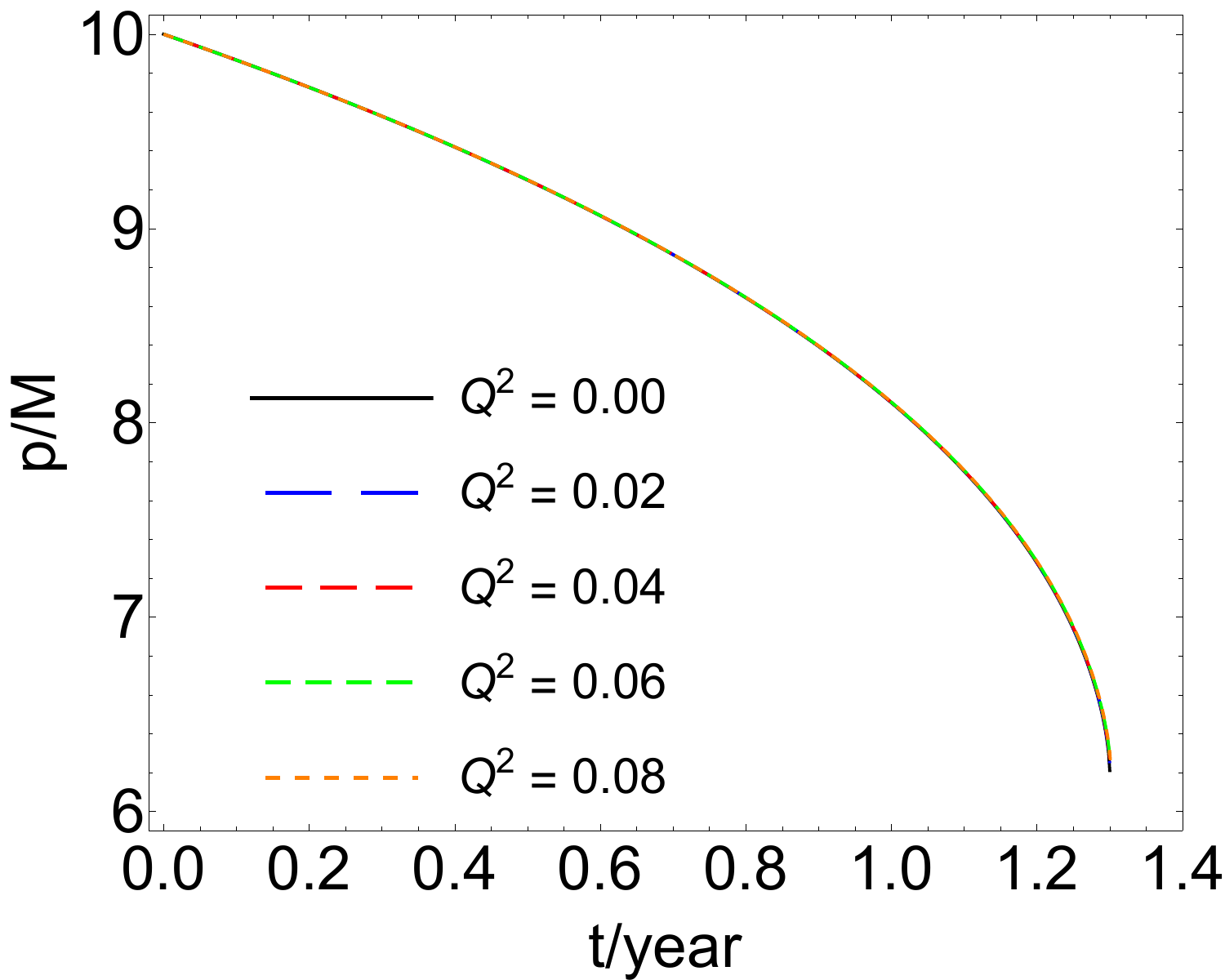}}
	\hspace{5mm}
	\vspace{2mm}
	{\includegraphics[scale =0.28]{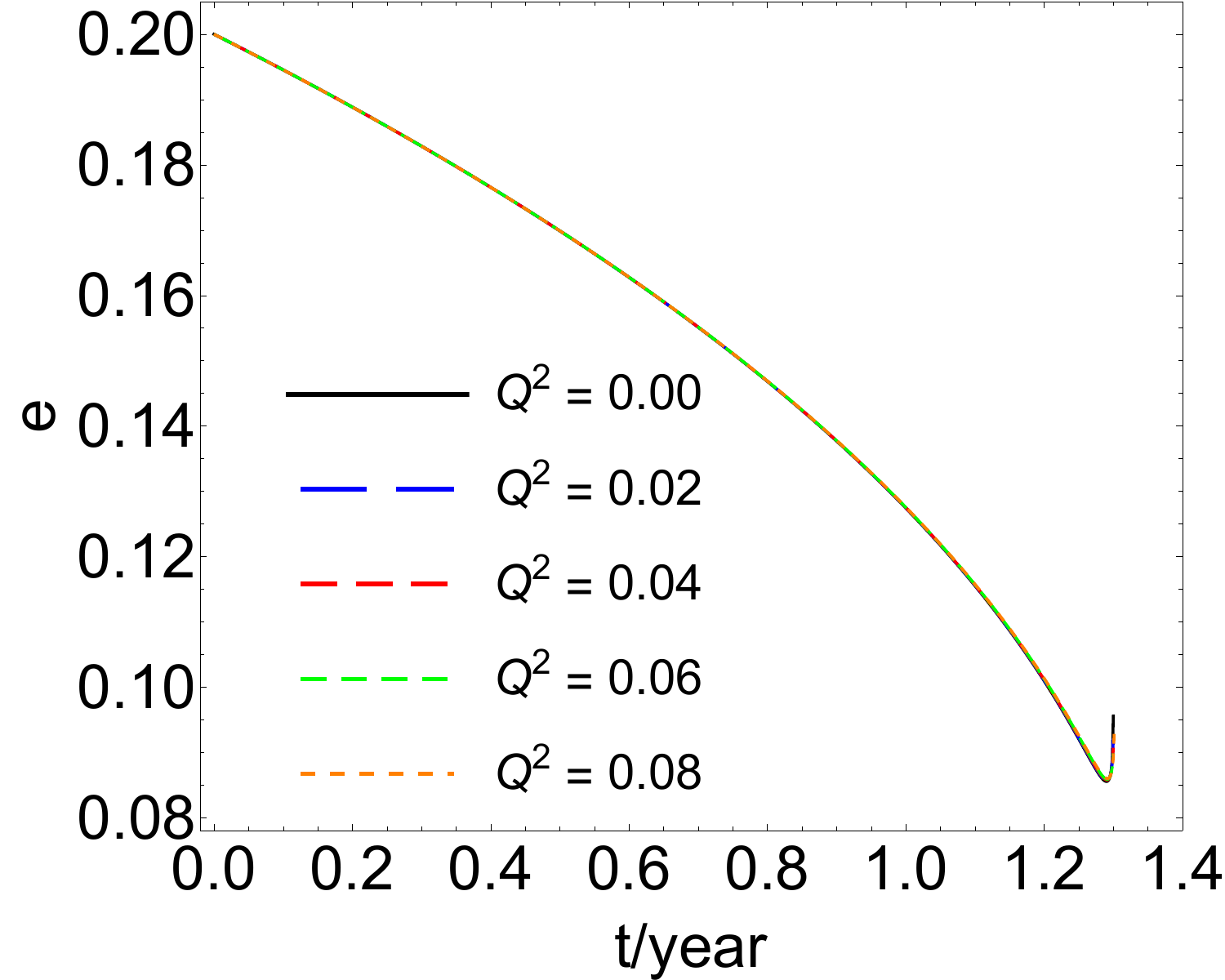}}
	{\includegraphics[scale =0.28]{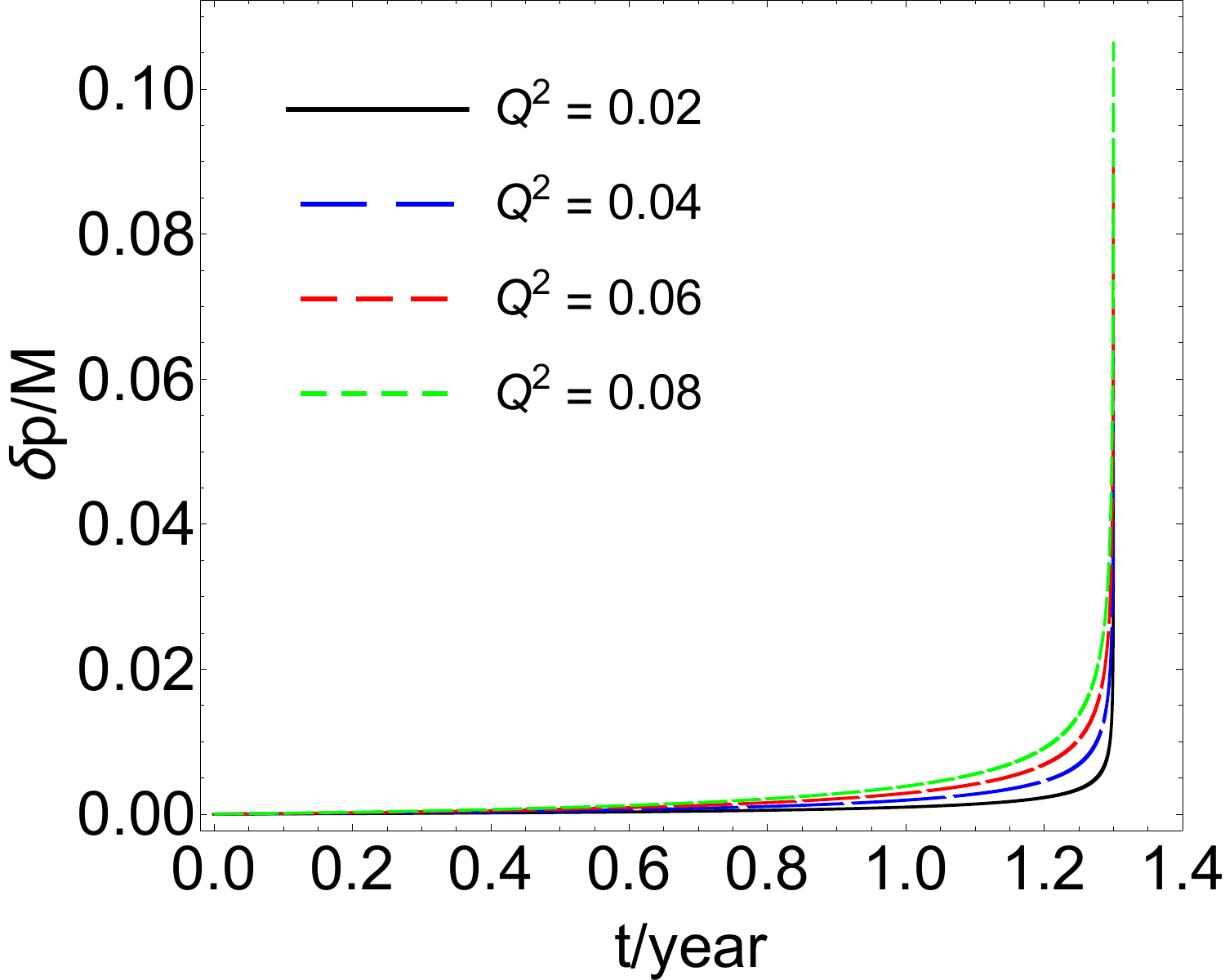}}
	\hspace{5mm}
	{\includegraphics[scale =0.28]{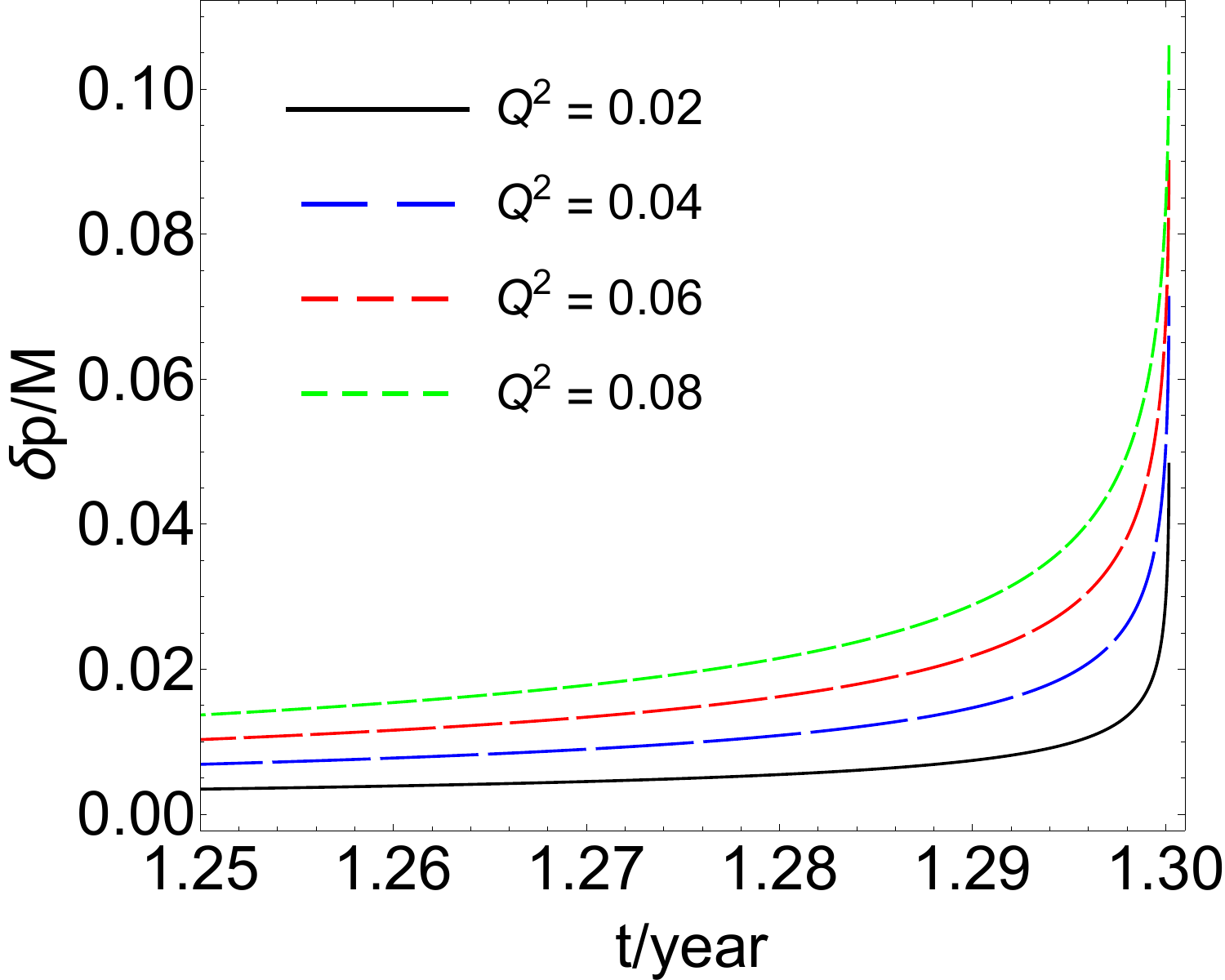}}
	{\includegraphics[scale =0.28]{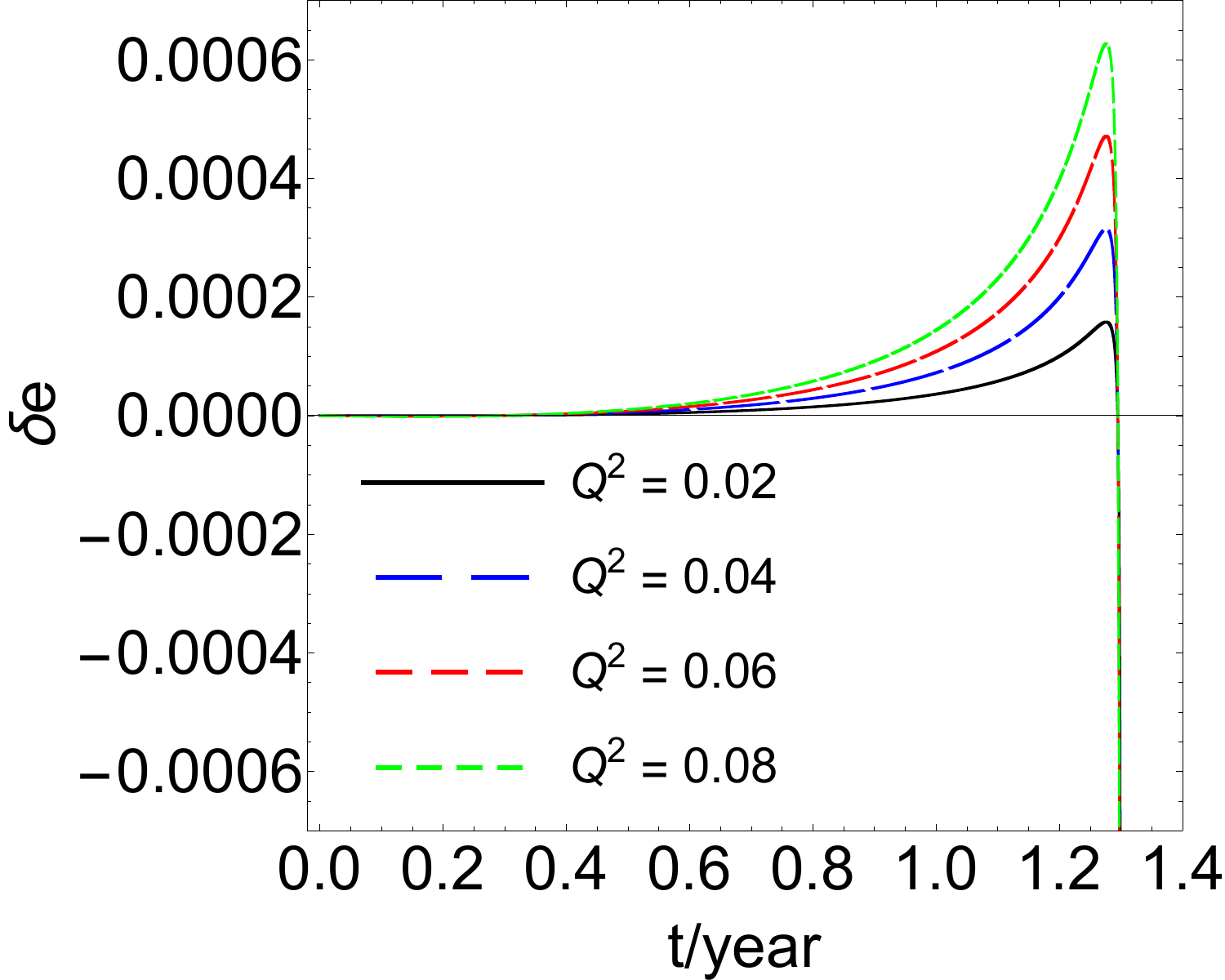}}
	\hspace{5mm}
	{\includegraphics[scale =0.28]{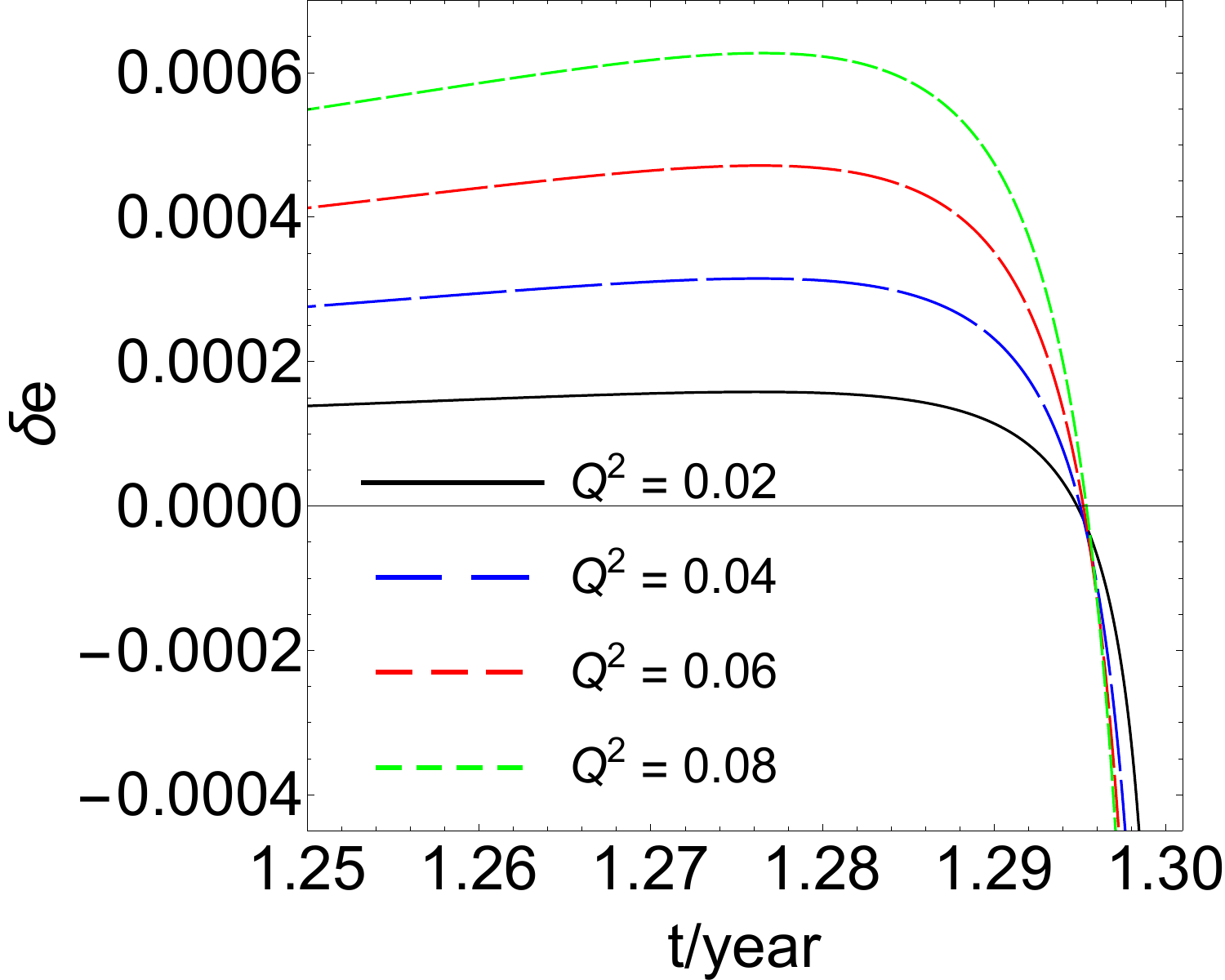}}
	\caption{The orbital evolution under radiation reaction for a small object of mass $m = 10 M_\odot$ orbiting in the equatorial plane around a supermassive static Sen black hole of mass $M = 10^6 M_\odot$, with initial semi-latus rectum $p_0=10M$ and eccentricity $e_0=0.2$. Top row: the semi-latus rectum $p$ (left) and the eccentricity $e$ (right) as functions of time. Middle and bottom rows: the differences $\delta p $ and $\delta e $ relative to the Schwarzschild orbit, shown over the full observation (left) and magnified at the final stage (right). }
	\label{plot-pe-e2}
\end{figure}

Equations~\eqref{dpdt} and \eqref{dedt}, supplemented by Eqs.~\eqref{eflux} and \eqref{lflux} through the balance condition, form a closed system for the orbital parameters $p(t)$ and $e(t)$. We integrate this system numerically for two representative orbits with initial semi-latus rectum $p_0=10M$ and orbital eccentricity $e_0=0.1$ or $e_0=0.2$. The results are plotted in Figs.~\ref{plot-pe-e1} and \ref{plot-pe-e2}. The upper panels of Figs.~\ref{plot-pe-e1} and \ref{plot-pe-e2} display the semi-latus rectum $p$ and orbital eccentricity $e$ as functions of time. Under radiation reaction, the semi-latus rectum $p$ decreases monotonically and the orbit shrinks. The eccentricity $e$ also decreases over most of the inspiral, which corresponds to a gradual circularization, but this decrease is not strictly monotonic near the end of the evolution. To isolate the charge effect, we compare each Sen orbit with the Schwarzschild orbit that shares the same initial values $p_0$ and $e_0$. The resulting shifts in the orbital elements are defined by
\bqn\lb{dpdef}
\delta p(Q^2) = p(Q^2) - p(0),
\eqn
and 
\bqn\lb{dedef}
\delta e(Q^2) = e(Q^2) - e(0),
\eqn 
where $p(Q^2)$ and $e(Q^2)$ denote the semi-latus rectum and the eccentricity of the Sen inspiral at time $t$, and $p(0)$ and $e(0)$ are the corresponding Schwarzschild values. The lower panels of Figs.~\ref{plot-pe-e1} and \ref{plot-pe-e2} plot these differences. Both are positive through most of the inspiral. A positive $\delta p$ means that the charged orbit has spiraled in less than the Schwarzschild orbit at the same time. The charge therefore slows the inspiral, and the orbit keeps a larger $p$ and a larger $e$ through most of the evolution. The two shifts, however, behave differently at the very end of the observation. The shift $\delta p$ remains positive throughout and grows rapidly as the orbit approaches the separatrix. The shift $\delta e$ reaches a maximum shortly before the end of the inspiral and then drops through zero to negative values. This final stage occurs near the last stable orbit, where the denominator $[(p-6)^2-4e^2]$ of Eqs.~\eqref{dpdt} and \eqref{dedt} vanishes and the adiabatic evolution breaks down. The behavior of $\delta e$ in this final stage should therefore not be overinterpreted.

\begin{figure}[!t]
	\centering
	{\includegraphics[scale =0.28]{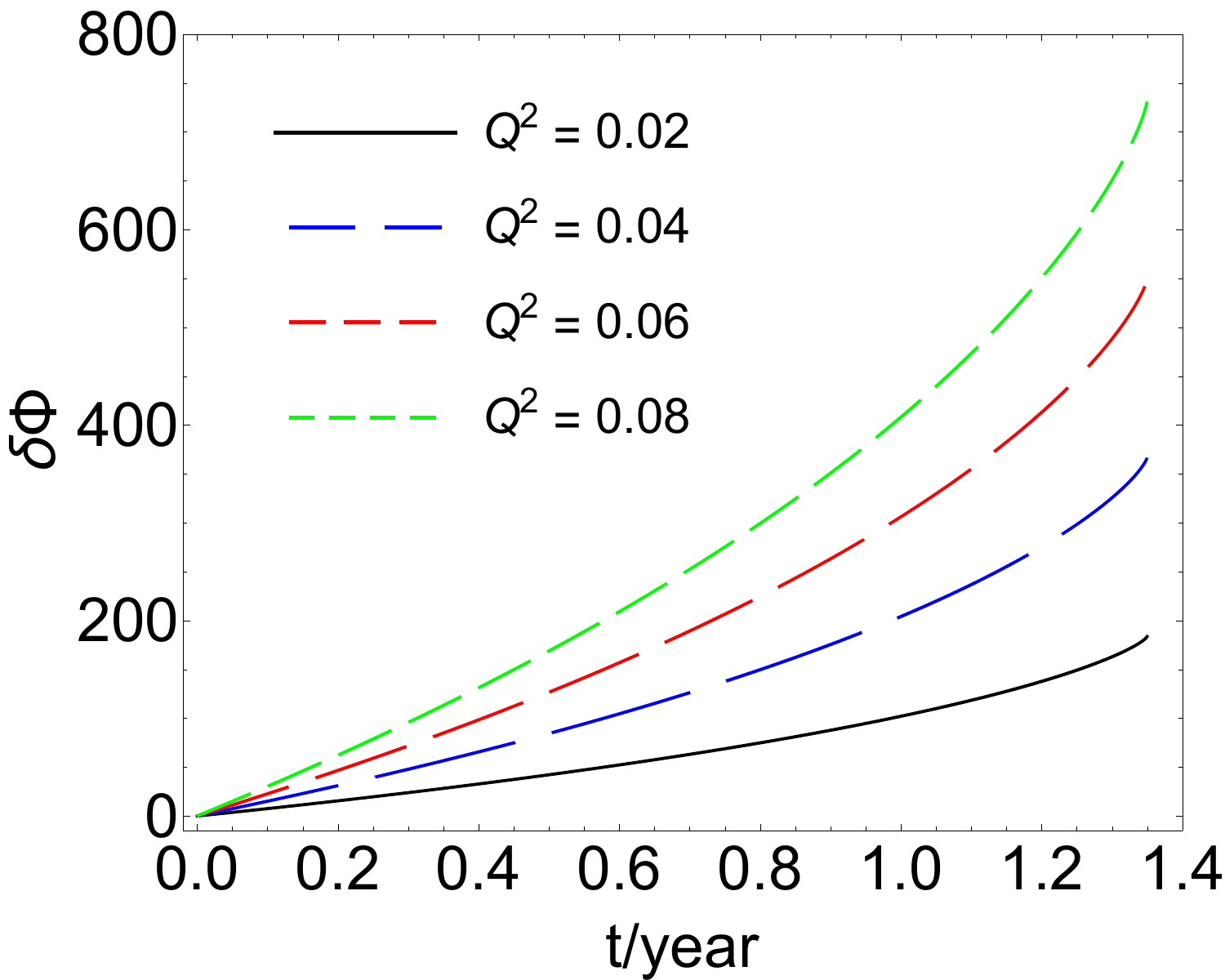}}
	\hspace{5mm}
	\vspace{2mm}
	{\includegraphics[scale =0.28]{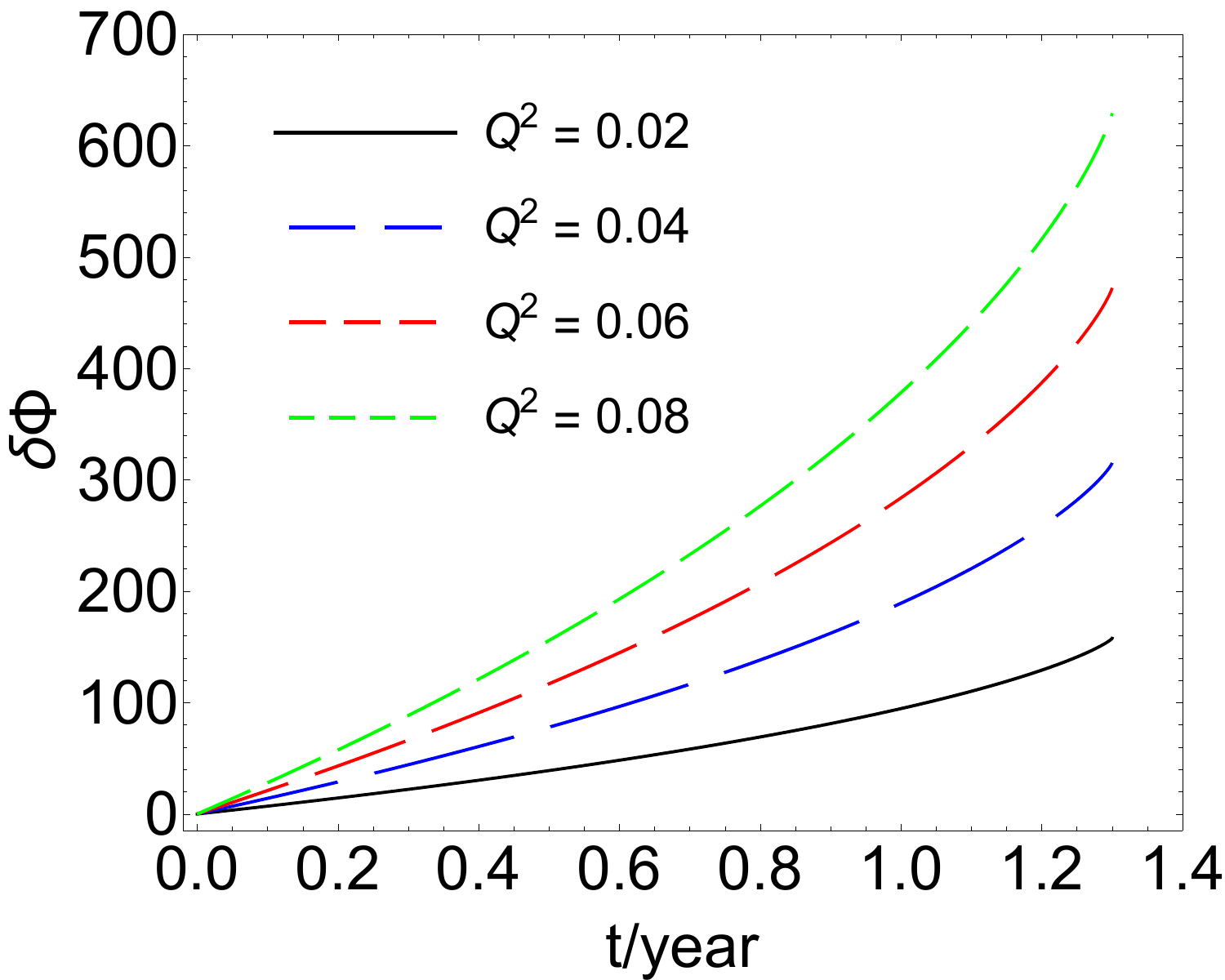}}
	\caption{The accumulated dephasing $\delta \Phi$ between the Sen inspiral and the Schwarzschild inspiral, for $p_0=10M$ with $e_0=0.1$ (left) and $e_0=0.2$ (right). }
	\label{plot-dephase}
\end{figure}

We define the azimuthal phase of the orbit as
\bqn
\Phi_\phi(t) = \int^{t}_{0}\Omega_\phi (p(t'),~e(t')) dt'.
\eqn
Beyond the shifts $\delta p$ and $\delta e$, the orbit also accumulates a phase difference relative to the Schwarzschild orbit. We quantify this dephasing through 
\bqn\lb{dephasedef}
\delta \Phi = \Phi_\phi(0) - \Phi_\phi(Q^2),
\eqn where $\Phi_\phi$ is the azimuthal phase of the orbit. Figure~\ref{plot-dephase} shows this dephasing as a function of time, with initial orbital eccentricity $e_0=0.1$ in the left panel and $e_0=0.2$ in the right panel. The dephasing grows slowly at first and then accelerates as the inspiral proceeds. The positive dephasing reflects the slower azimuthal advance of the charged orbit, which lags behind the Schwarzschild orbit in phase. This accumulated lag is what ultimately separates the Sen waveform from the Schwarzschild waveform.

\section{Gravitational Waves}
\label{sec4}
\renewcommand{\theequation}{4.\arabic{equation}} 
\setcounter{equation}{0}

In this section, we construct the gravitational waveform from the inspiral trajectory obtained in Sec.~\ref{sec3}. We adopt the AAK framework \cite{Chua:2015,Chua:2017,Barack:2004,Babak:2007}, which injects the exact relativistic frequencies of the bound orbit into the flat-space quadrupole formula. In this way, the AAK method reproduces the correct orbital phasing at a fraction of the computational cost of a full Teukolsky calculation, and it has become a standard tool for scoping EMRI data-analysis studies. Its accuracy is adequate for the parameter-estimation study carried out below.

Far from the source, the emitted gravitational wave is fully encoded in the transverse-traceless (TT) part of the metric perturbation, which takes the form~\cite{Misner:1973prb}
\bqn\lb{hij}
h_{ij} = \frac{2}{D} \left( P_{ik} P_{jl} - \frac{1}{2} P_{ij} P_{kl} \right) \ddot{\mathcal{Q}}^{kl},
\eqn
where $D$ is the luminosity distance separating the source from the observer. The tensor $P_{ij} = \delta_{ij} - \hat{n}_i \hat{n}_j$ projects onto the plane transverse to the direction of propagation $\hat{n}$, and the combination $P_{ik}P_{jl} - \frac{1}{2}P_{ij}P_{kl}$ is the TT projection operator, which extracts the transverse, trace-free part of $\ddot{\mathcal{Q}}^{kl}$.

Because a bound equatorial orbit is biperiodic, with fundamental frequencies $\Omega_r$ and $\Omega_\phi$ derived in Sec.~\ref{sec2}, the gravitational waveforms are periodic in the orbital phases and admits a discrete harmonic decomposition, a standard multipole decomposition of the gravitational radiation \cite{Thorne:1980ru}. Splitting the waveforms into its two independent polarization states, one writes~\cite{Barack:2004}
\bqn\lb{hpolar}
h_{+,\times} = \sum_{n=1}^{\infty} A_n^{+,\times},
\eqn
where $h_+$ and $h_\times$ are the plus and cross polarizations, respectively. And $A_n^{+,\times}$ denotes the amplitude of the $n$-th harmonic of each polarization. The sum begins at $n=1$ because the $n=0$ term is time-independent and therefore does not radiate. Each harmonic oscillates at a frequency given by an integer combination of the two fundamental frequencies. In this work, the infinite series is truncated at $n_{\rm max}=20$, and the convergence of this truncation is examined in the Appendix~\ref{appendix}. Each harmonic amplitude follows from projecting the quadrupole waveform onto the two polarization states. The result separates cleanly into three ingredients: the viewing geometry, carried by the inclination; the relativistic precession, carried by the rotation angle $\gamma = \Phi_\phi(t) - \Phi_r(t)$; and the orbital shape, carried by the coefficient functions $a_n$, $b_n$, and $c_n$~\cite{Barack:2004}. Explicitly,
\begin{align}
A_n^+ &= \left[ 1 + (\hat{L} \cdot \hat{n})^2 \right] \left[ b_n \sin(2\gamma) - a_n \cos(2\gamma) \right] + \left[ 1 - (\hat{L} \cdot \hat{n})^2 \right] c_n, \lb{Anplus}\\
A_n^\times &= 2(\hat{L} \cdot \hat{n}) \left[ b_n \cos(2\gamma) + a_n \sin(2\gamma) \right]. \lb{Ancross}
\end{align}
The geometric content is contained in the inner product $\hat{L}\cdot\hat{n}=\cos\iota$, where $\hat{L}$ is the unit vector along the orbital angular momentum, and $\iota$ is the inclination angle between the orbital plane and the line of sight. For an equatorial orbit the inclination is fixed by the sky position $(\theta_S, \phi_S)$ of the source and the orientation $(\theta_K, \phi_K)$ of the orbital angular momentum through~\cite{Barack:2004}
\bqn
\hat{L} \cdot \hat{n} = \cos(\theta_K) \cos(\theta_S) + \sin(\theta_K) \sin(\theta_S) \cos(\phi_K - \phi_S).
\eqn
The eccentricity dependence is encoded in the three coefficient functions~\cite{Peters:1963, Peters:1964}
\begin{align}
	a_n &= -n\mathcal{A} \Big[ J_{n-2}(ne) - 2e J_{n-1}(ne)  + \frac{2}{n} J_n(ne) + 2e J_{n+1}(ne) - J_{n+2}(ne) \Big]   \cos(n\Phi_r(t)), \lb{an} \\
	b_n &= -n\mathcal{A}\sqrt{1 - e^2} \left[ J_{n-2}(ne) - 2J_n(ne) + J_{n+2}(ne) \right] \sin(n\Phi_r(t)), \lb{bn}\\
	c_n &= 2\mathcal{A}J_n(ne) \cos(n\Phi_r(t)), \lb{cn}
\end{align}
where $J_n(ne)$ stands for the Bessel function of the first kind of order $n$ evaluated at $ne$. The eccentricity $e$ appears both in the argument of these Bessel functions and in the explicit prefactors, so the harmonic content of the waveform depends strongly on $e$. The coefficients $a_n$ and $b_n$ describe the two independent quadrupole components in the orbital plane, while the coefficient $c_n$ describes the component normal to the orbital plane and contributes only when the orbit is not viewed face-on.

To generate concrete gravitational waveforms, we choose a central black hole of mass $M = 10^6\,M_\odot$ and a secondary of mass $m = 10\,M_\odot$. We place the source at a luminosity distance $D = 1\,\mathrm{Gpc}$ and adopt an observation duration $T = 1\,\mathrm{yr}$, with sky position $(\theta_S, \phi_S) = (\pi/3, \pi/2)$ and orbital orientation $(\theta_K, \phi_K) = (\pi/4, \pi/4)$. Together with the orbital evolution described in Sec.~\ref{sec3}, these choices fully determine the waveforms.

\begin{figure}[!t]
	\centering
	{\includegraphics[scale =0.2]{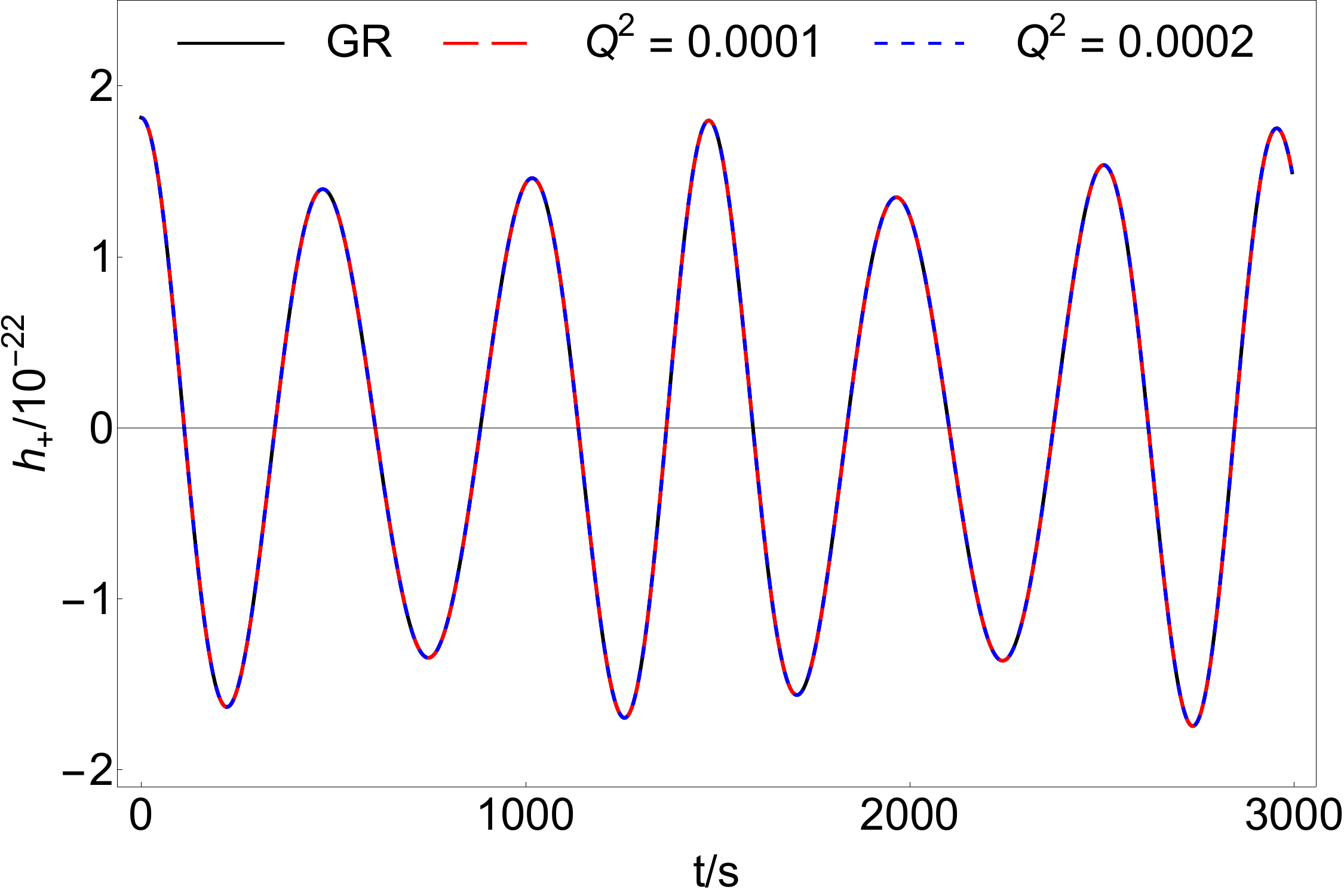}}
	\hspace{5mm}
	{\includegraphics[scale =0.2]{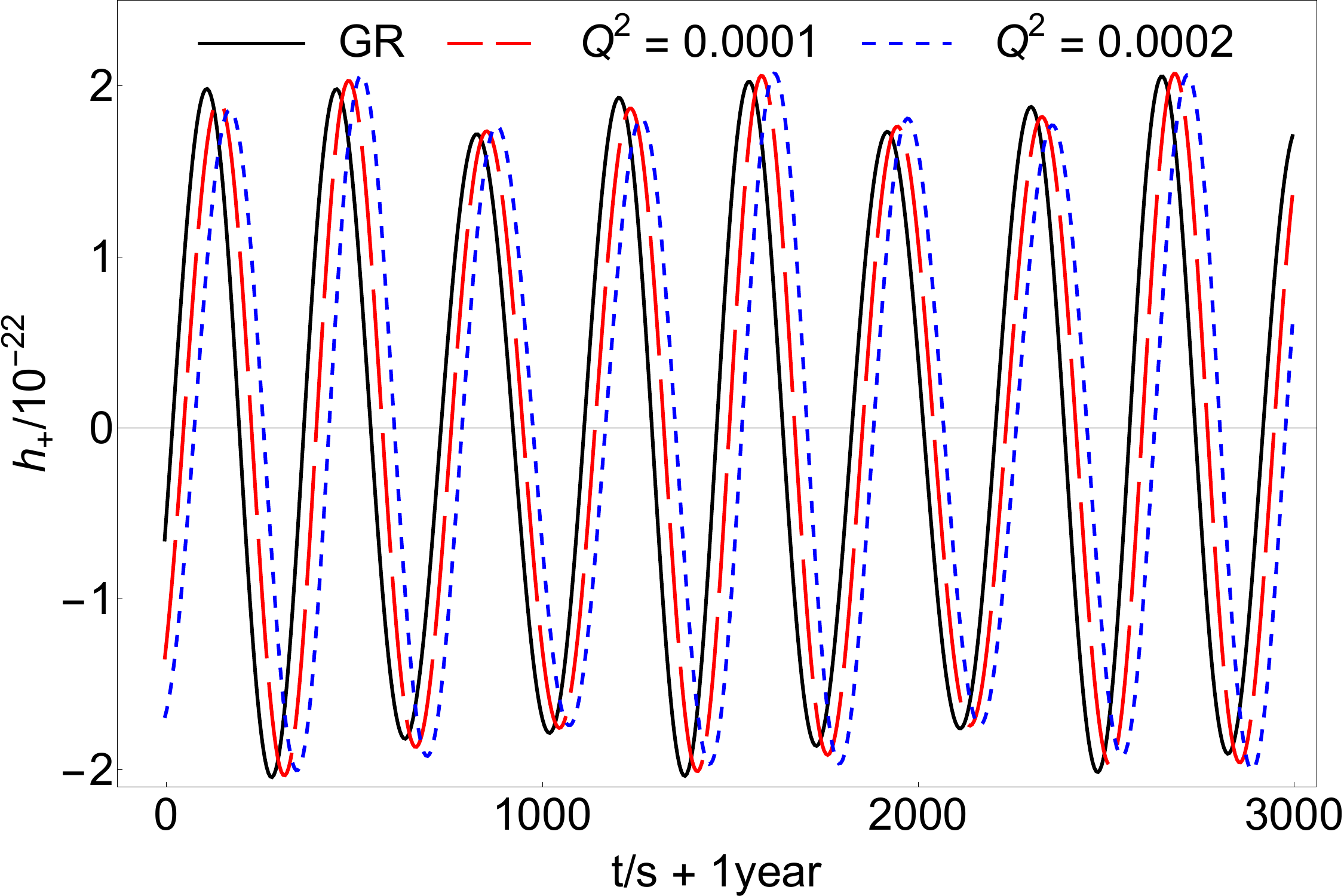}}
	\vspace{2mm}
	{\includegraphics[scale =0.2]{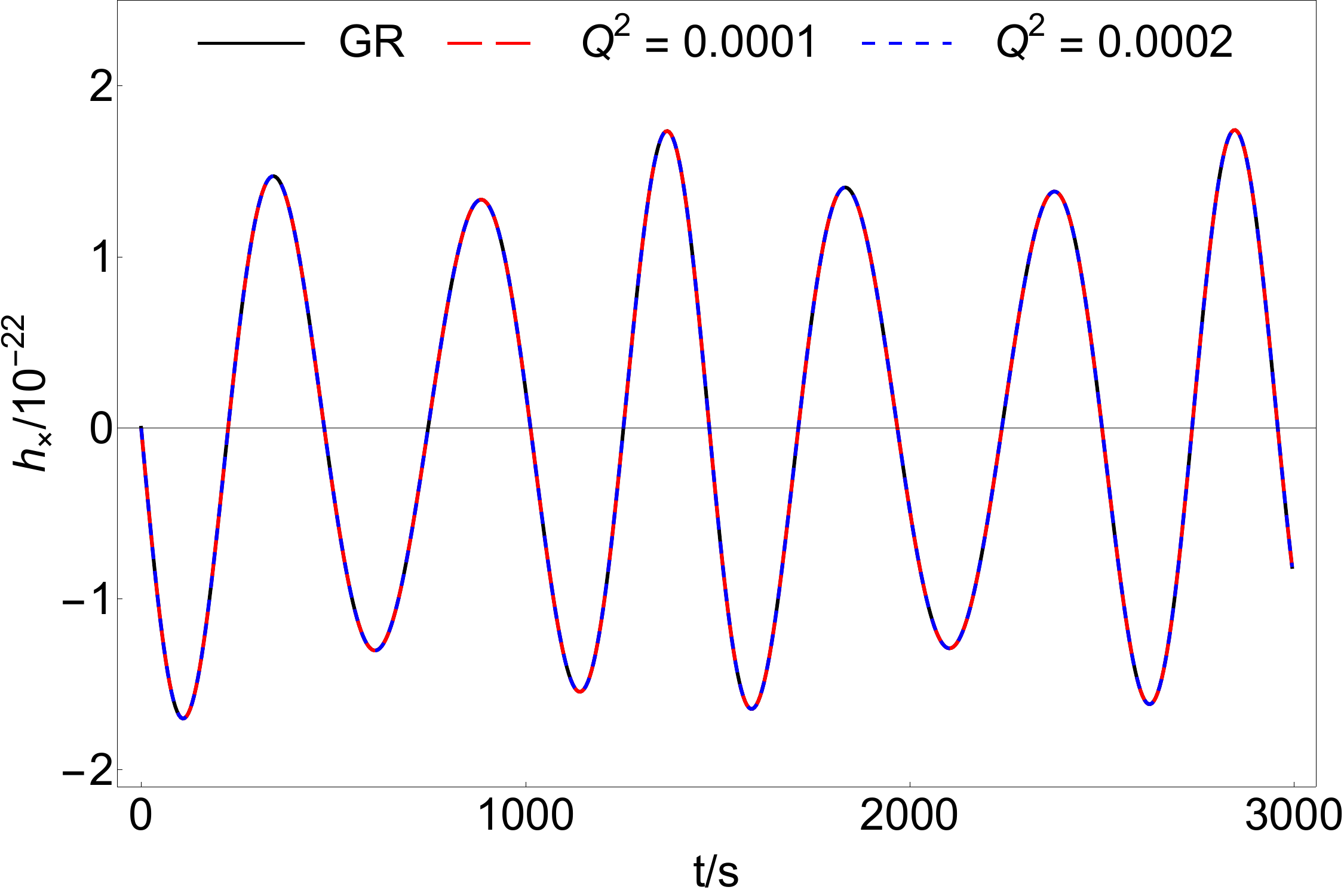}}
	\hspace{5mm}
	{\includegraphics[scale =0.2]{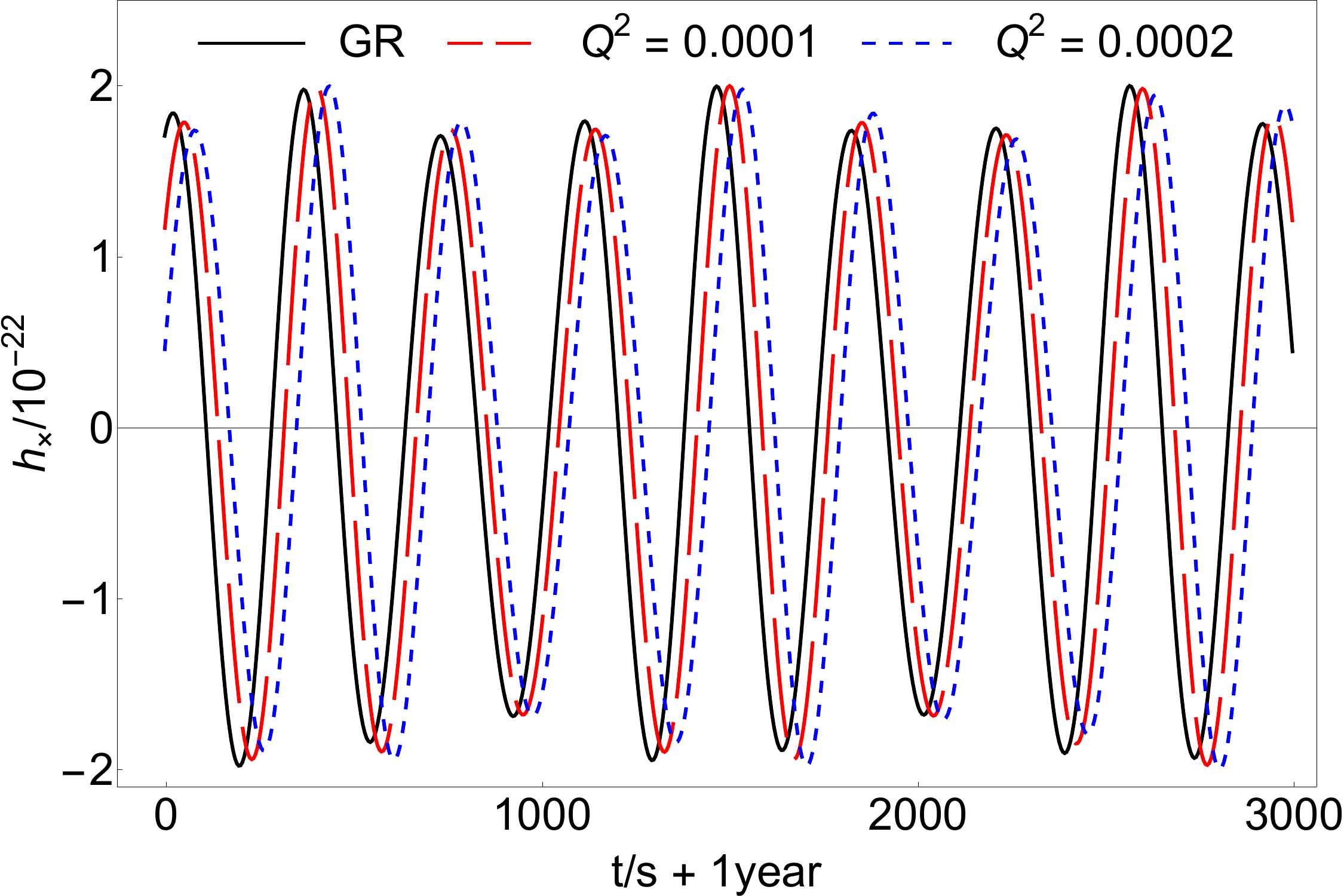}}
	\caption{The gravitational waveforms for an inspiral with $p_0=10M$ and $e_0=0.1$. The upper and lower rows show the plus polarization $h_+$ and the cross polarization $h_\times$, respectively. The left column corresponds to the beginning of the observation, and the right column to a window of the same duration one year later.}
	\label{gravitational-waveforms-e1}
\end{figure}

\begin{figure}[!t]
	\centering
	{\includegraphics[scale =0.2]{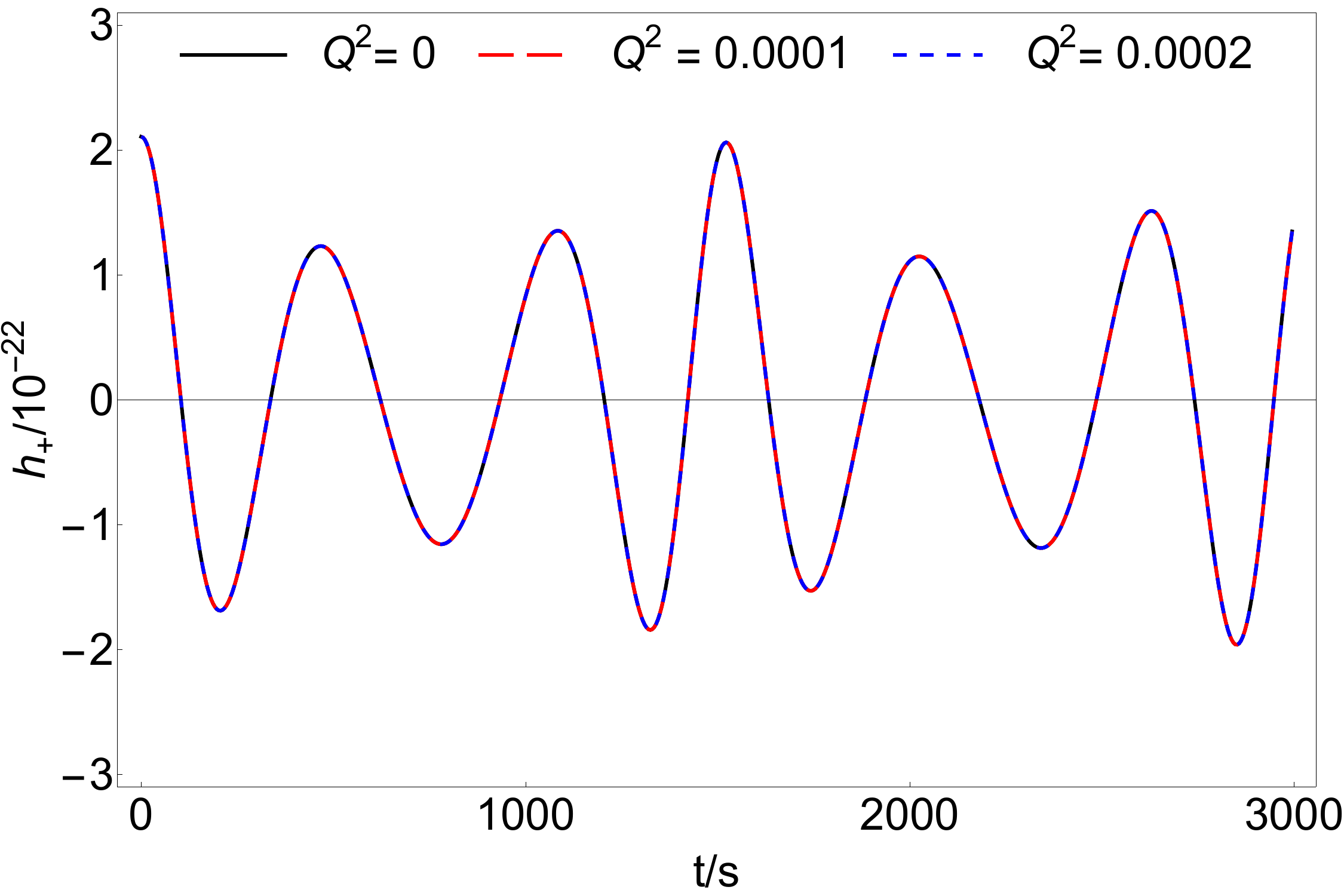}}
	\hspace{5mm}
	{\includegraphics[scale =0.2]{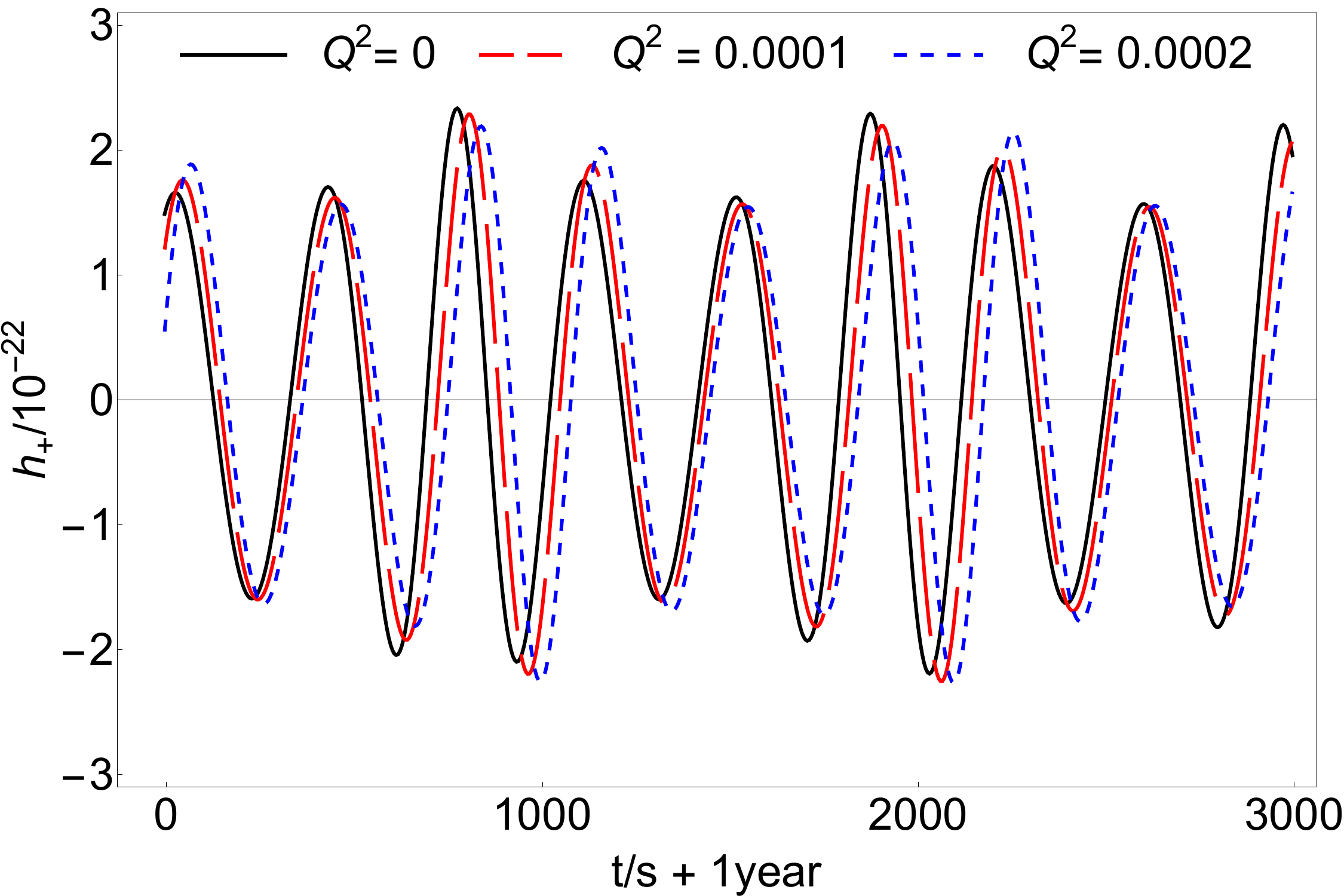}}
	\vspace{2mm}
	{\includegraphics[scale =0.2]{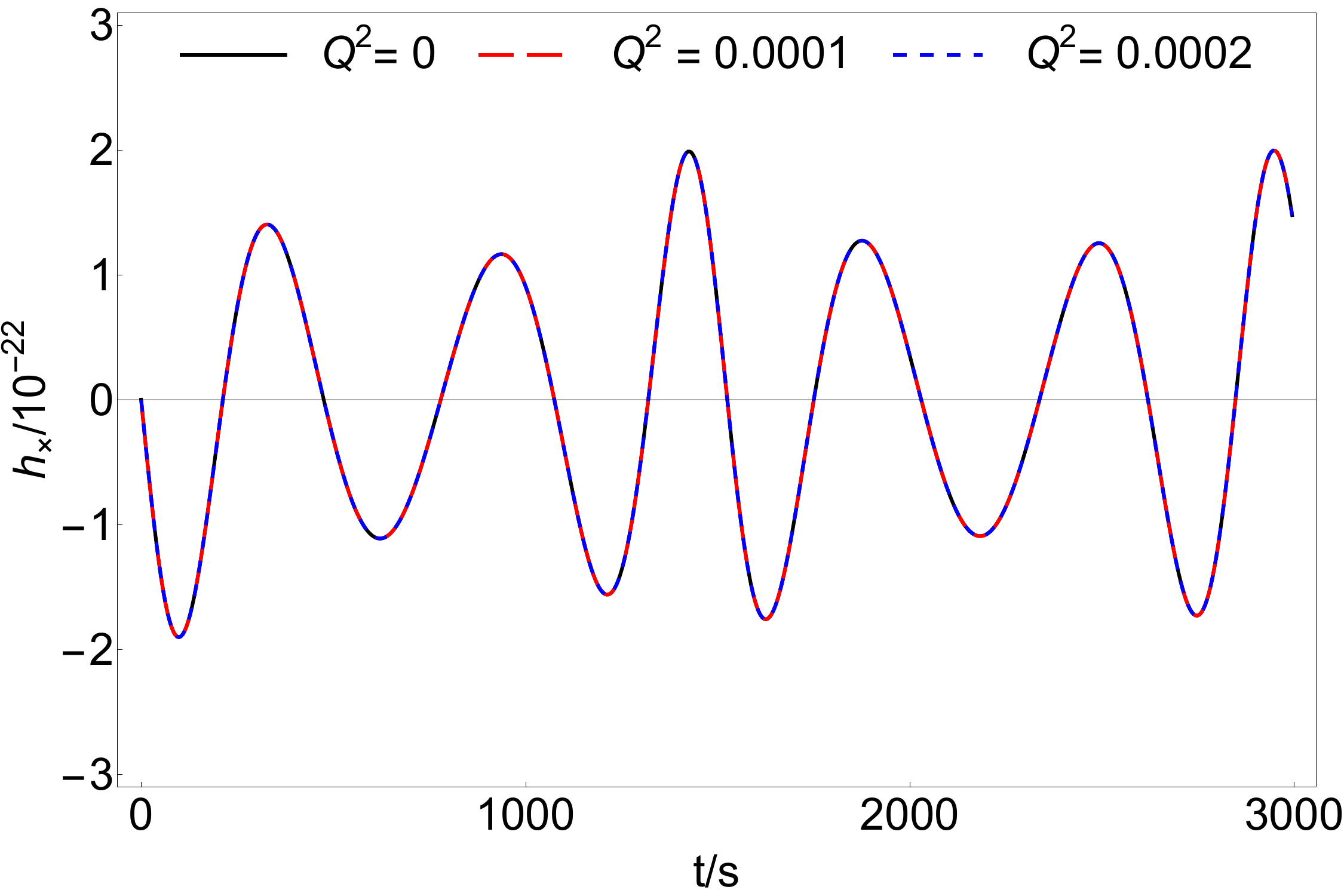}}
	\hspace{5mm}
	{\includegraphics[scale =0.2]{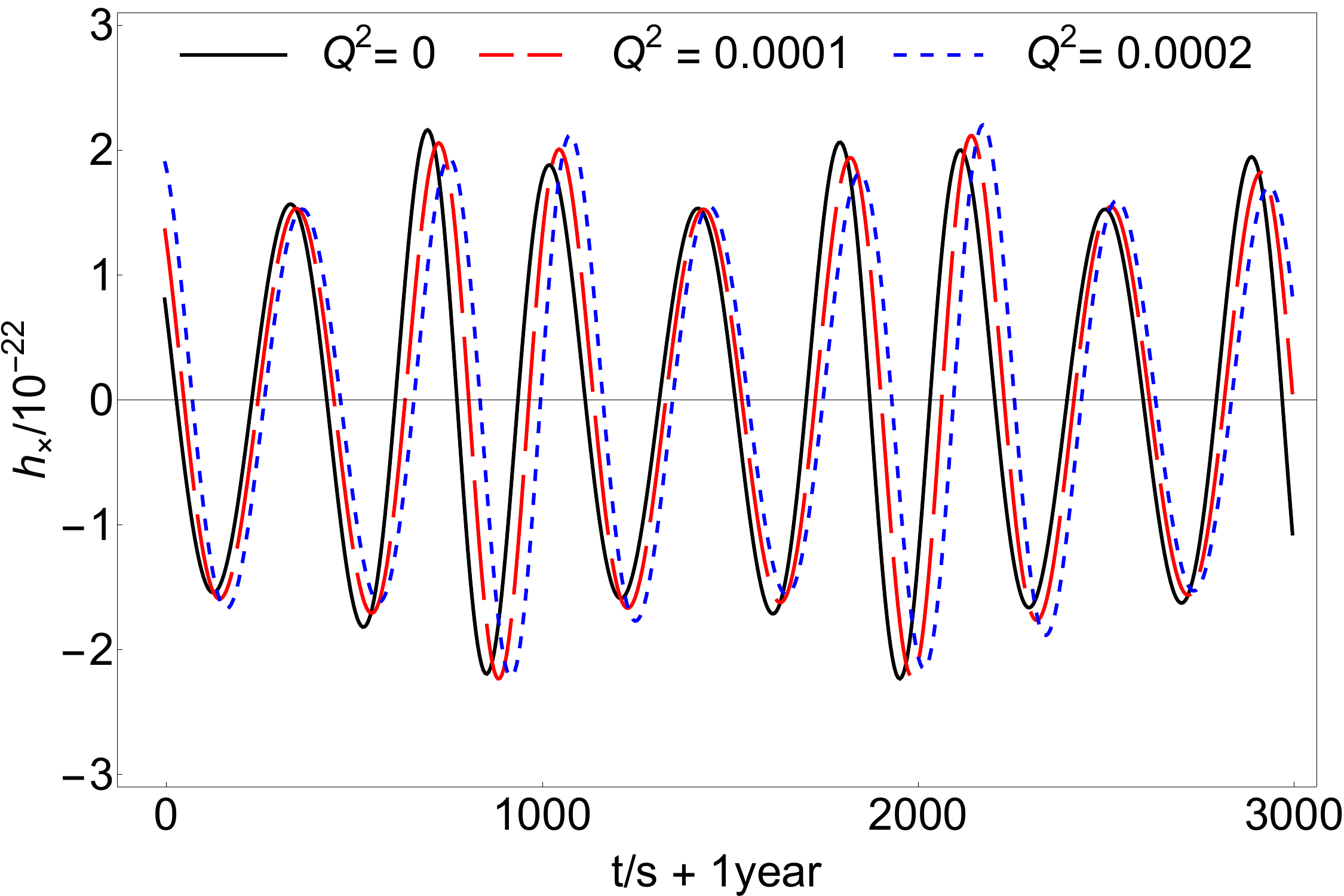}}
	\caption{The gravitational waveforms for an inspiral with $p_0=10M$ and $e_0=0.2$. The upper and lower rows show the plus polarization $h_+$ and the cross polarization $h_\times$, respectively. The left column corresponds to the beginning of the observation, and the right column to a window of the same duration one year later.}
	\label{gravitational-waveforms-e2}
\end{figure}

Figures~\ref{gravitational-waveforms-e1} and \ref{gravitational-waveforms-e2} show the resulting gravitational waveforms. In each panel, the Schwarzschild case $Q^2=0$ is compared with the Sen cases $Q^2=10^{-4}$ and $Q^2=2\times 10^{-4}$. At the beginning of the observation (left column), the three curves are visually indistinguishable, because the charge enters the waveform only through the accumulated phase, which is negligible at early times. One year later (right column), the secular dephasing has become manifest: the $Q^2=10^{-4}$ and $Q^2=2\times 10^{-4}$ waveforms are clearly displaced from the Schwarzschild one, with the offset growing monotonically with $Q^2$. Consistent with Sec.~\ref{sec3}, the charged waveforms are phase-lagged relative to the Schwarzschild waveform, since the charge slows the inspiral and thereby retards phase accumulation. Figures~\ref{gravitational-waveforms-e1} and \ref{gravitational-waveforms-e2} also reveal the imprint of orbital eccentricity. For the mildly eccentric inspiral of Fig.~\ref{gravitational-waveforms-e1}, the waveform is nearly sinusoidal. The more eccentric orbit in Fig.~\ref{gravitational-waveforms-e2} excites higher harmonics that distort the profile and modulate the cycle-to-cycle envelope. The accumulated dephasing is nonetheless evident in both cases, and this effect underlies the measurement sensitivity quantified in the next section.

\section{Parameter Estimation}
\label{sec5}
\renewcommand{\theequation}{5.\arabic{equation}} 
\setcounter{equation}{0}

We use the gravitational waveforms constructed in Sec.~\ref{sec4} to address the central question of this work: how accurately can a future space-based detector measure the charge parameter $Q^2$ of the static Sen black hole? We answer it with two complementary tools. The waveform mismatch~\cite{Lindblom:2008cm} identifies the smallest charge for which the Sen waveform departs from the Schwarzschild template by more than the noise permits, thereby establishing the threshold of distinguishability. The FIM~\cite{Vallisneri:2008} then converts the accumulated dephasing into a quantitative $1 \sigma$ uncertainty, $\sigma (Q^2)$.

A space-based interferometer does not observe the two polarization amplitudes $h_+$ and $h_\times$ directly. Each data channel instead records a linear combination of the two, weighted by antenna pattern functions that depend on the instantaneous relative orientation of the detector and the source~\cite{Barack:2003fp}. For LISA, the response $h_{\tx{I,II}}$ of the two independent Michelson channels is given by
\bqn\lb{strain}
h_{\tx{I,II}} = \f{\sqrt{3}}{2}  \left( F^{+}_{\tx{I,II}} h_{+}+ F^{\times}_{\tx{I,II}} h_{\times} \right),
\eqn 
where $F^{+}_{\text{I,II}}$ and $F^{\times}_{\text{I,II}}$ are the antenna pattern functions of the two channels \cite{Cornish:2003,Robson:2019}. The prefactor $\sqrt{3}/2$ follows from the $60^{\circ}$ opening angle of the equilateral LISA constellation, and the subscripts $\text{I}$ and $\text{II}$ label the two independent Michelson interferometers formed from the three LISA arms. Both channels are retained in the analysis below. The antenna pattern functions depend on the source direction and the polarization and take the explicit form~\cite{Cutler:1997ta}
\begin{align}
	F_{\text{I}}^+ &= \frac{1}{2} (1 + \cos^2 \Theta) \cos(2\Phi) \cos(2\psi) - \cos \Theta \sin(2\Phi) \sin(2\psi) , \lb{FIplus}\\
	F_{\text{I}}^\times &= \frac{1}{2} (1 + \cos^2 \Theta) \cos(2\Phi) \sin(2\psi) + \cos \Theta \sin(2\Phi) \cos(2\psi) , \lb{FIcross}\\
	F_{\text{II}}^+ &= \frac{1}{2} (1 + \cos^2 \Theta) \sin(2\Phi) \cos(2\psi) + \cos \Theta \cos(2\Phi) \sin(2\psi) , \lb{FIIplus}\\
	F_{\text{II}}^\times &= \frac{1}{2} (1 + \cos^2 \Theta) \sin(2\Phi) \sin(2\psi) - \cos \Theta \cos(2\Phi) \cos(2\psi) . \lb{FIIcross}
\end{align}
Because LISA revolves around the Sun, the source direction and the polarization angle vary over one orbital period, so the quantities $\Theta$, $\Phi$, and $\psi$ are all periodic functions of time. Here $\Theta(t)$ and $\Phi(t)$ denote the polar and azimuthal angles that locate the source relative to the detector, and they are given by~\cite{Barack:2004}
\begin{align}
	\cos \Theta(t) &= \frac{1}{2} \cos \theta_S - \frac{\sqrt{3}}{2} \sin \theta_S \cos \left( \frac{2\pi t}{T} - \phi_S \right), \\
	\Phi(t) &= \frac{2\pi t}{T} + \tan^{-1} \left[ \frac{\sqrt{3} \cos \theta_S + \sin \theta_S \cos (2\pi t/T - \phi_S)}{2 \sin \theta_S \sin (2\pi t/T - \phi_S)} \right], 
\end{align}
where $\theta_S$ and $\phi_S$ fix the sky position of the source in the solar-system barycentric frame: $\theta_S$ is the polar angle measured from the ecliptic pole and $\phi_S$ the azimuthal angle in the ecliptic plane. Here $T$ denotes the orbital period of the LISA constellation, which coincides with the one-year observation time assumed in this work. The polarization angle $\psi$ is fixed by the orientation of the orbital angular momentum of the source and satisfies~\cite{Barack:2004}
\begin{align}
	\tan \psi &= \Big[ \big\{ \cos \theta_K - \sqrt{3} \sin \theta_K \cos (2\pi t/T - \phi_K) \big\} - 2 \cos \Theta(t) \big\{ \cos \theta_K \cos \theta_S + \sin \theta_K \sin \theta_S \cos (\phi_K - \phi_S) \big\} \Big] / \nb\\
	&\quad \Big[ \sin \theta_K \sin \theta_S \sin (\phi_K - \phi_S) - \sqrt{3} \cos (2\pi t/T) \big\{ \cos \theta_K \sin \theta_S \sin \phi_S - \cos \theta_S \sin \theta_K \sin \phi_K \big\} \nb\\
	& \quad- \sqrt{3} \sin (2\pi t/T)  \big\{ \cos \theta_S \sin \theta_K \cos \phi_K - \cos \theta_K \sin \theta_S \cos \phi_S \big\} \Big],
\end{align}
where $\theta_K$ and $\phi_K$ specify the direction of the orbital angular momentum vector $\hat{L}$ introduced in Sec.~\ref{sec4} in the same barycentric frame. Collectively, Eqs.~\eqref{FIplus}--\eqref{FIIcross} together with the three angle relations above determine the instantaneous LISA response to the signal and complete the detector model required for the statistical analysis that follows.

To compare two signals in the presence of detector noise, we introduce the noise-weighted inner product. For two waveforms $h_1$ and $h_2$ it is defined as~\cite{Cutler:1994ys}
\bqn\lb{inner}
\langle h_1|h_2 \rangle = 2 \sum_{\lambda = \text{I,II}}\int^{f_\tx{max}} _{f_\tx{min}} \f{\tilde{h}_{1,\lambda}(f) \tilde{h}^\ast_{2,\lambda}(f) + \tilde{h}^\ast_{1,\lambda}(f) \tilde{h}_{2,\lambda}(f) }{S_{n}(f)} df,
\eqn
where a tilde denotes the Fourier transform, $S_n(f)$ is the one-sided noise power spectral density of LISA \cite{Robson:2019}, and the sum runs over the two independent channels. The factor of $2$ converts the integral to the standard one-sided convention, and the integration is restricted to the frequency band $[f_\tx{min}, f_\tx{max}]$ spanned by the signal. In this norm, the signal-to-noise ratio of a waveform $h$ reduces to $\rho = \sqrt{\langle h|h \rangle}$.

The overlap measures the similarity between two normalized waveforms and is defined as~\cite{Lindblom:2008cm}
\bqn\lb{overlap}
\mathcal{O}(h_1, h_2) =  \frac{\langle h_1|h_2 \rangle}{\sqrt{\langle h_1|h_1 \rangle\langle h_2|h_2 \rangle}}.
\eqn
It ranges from $0$ for orthogonal signals to $1$ for identical ones. Because an overall time translation and a constant phase shift carry no physical information, the meaningful figure of merit is the overlap maximized over the arrival-time offset $\Delta t$ and the initial-phase offset $\Delta\phi$. This maximized quantity, known as the faithfulness, is defined as
\bqn\lb{faithfulness function}
\mathcal{O}_{\tx{max}}(h_1, h_2) = \mathop{\text{max}}\limits_{\{\Delta t,\Delta \phi \}} \frac{\langle h_1|h_2 \rangle}{\sqrt{\langle h_1|h_1 \rangle\langle h_2|h_2 \rangle}}.
\eqn
Its complement defines the mismatch~\cite{Lindblom:2008cm}
\bqn\lb{mismatchdef}
\mathcal{M}(h_1, h_2) = 1 - \mathcal{O}_{\tx{max}}(h_1, h_2).
\eqn
A small mismatch signals two nearly indistinguishable waveforms, whereas a mismatch of order unity indicates a clean separation. The waveform of Sec.~\ref{sec4} depends on six intrinsic parameters: the initial semi-latus rectum $p_0$, the initial eccentricity $e_0$, the charge parameter $Q^2$, the secondary mass $m$, the central mass $M$, and the luminosity distance $D$. In the mismatch analysis, we rescale the luminosity distance to fix the signal-to-noise ratio to $\rho=10$. Two waveforms are then regarded as distinguishable when their mismatch exceeds the threshold $\mathcal{M}_c = N/(2\rho^2)=0.03$, where $N=6$ denotes the dimension of the intrinsic parameter space.

\begin{figure}[!t]
	\centering
	{\includegraphics[scale =0.3]{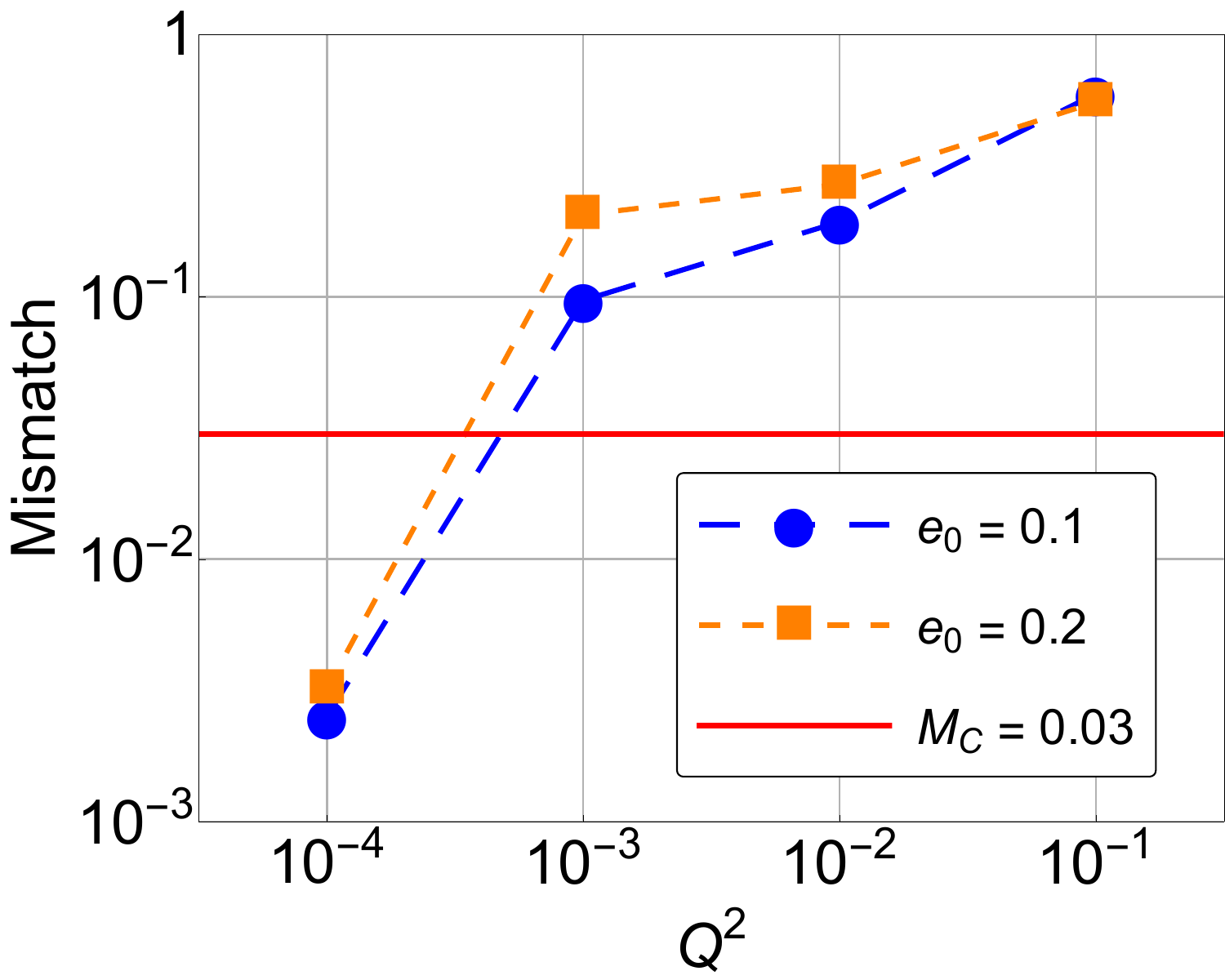}}
	\caption{The mismatch between the Schwarzschild waveform and the Sen waveforms as a function of the charge parameter $Q^2$, for the two initial eccentricities $e_0=0.1$ and $e_0=0.2$. The horizontal line marks the mismatch threshold $\mathcal{M}_c=0.03$.}
	\label{mismatch}
\end{figure}

We evaluate the mismatch between the Schwarzschild and Sen waveforms over the final one year of the inspiral, on a logarithmic grid $10^{-4}\le Q^2\le10^{-1}$ for $e_0=0.1$ and $e_0=0.2$. Figure~\ref{mismatch} shows the results. Along either curve, the mismatch grows monotonically with $Q^2$. At $Q^2=10^{-4}$, it remains of order $10^{-3}$ and safely below the threshold, because the dephasing accumulated over the observation is still too weak to appreciably degrade the overlap. The curves cross the line $\mathcal{M}_c=0.03$ at a charge of a few $10^{-4}$ and exceed it by a wide margin once $Q^2\gtrsim10^{-3}$. Throughout this interval, the $e_0=0.2$ curve sits above its $e_0=0.1$ counterpart. A more eccentric inspiral excites a richer harmonic spectrum, so the charge-induced phase shifts leave a stronger imprint on the overlap. Toward the largest charges, the two curves merge, with the mismatch saturating near $0.6$, at which point the two spacetimes are fully distinguishable for both eccentricities. A one-year LISA observation can therefore resolve the static Sen geometry from the Schwarzschild one above this charge, pinning $Q^2$ down to the $10^{-4}$ level. 

\begin{figure}[!t]
	\centering
	{\includegraphics[scale =0.25]{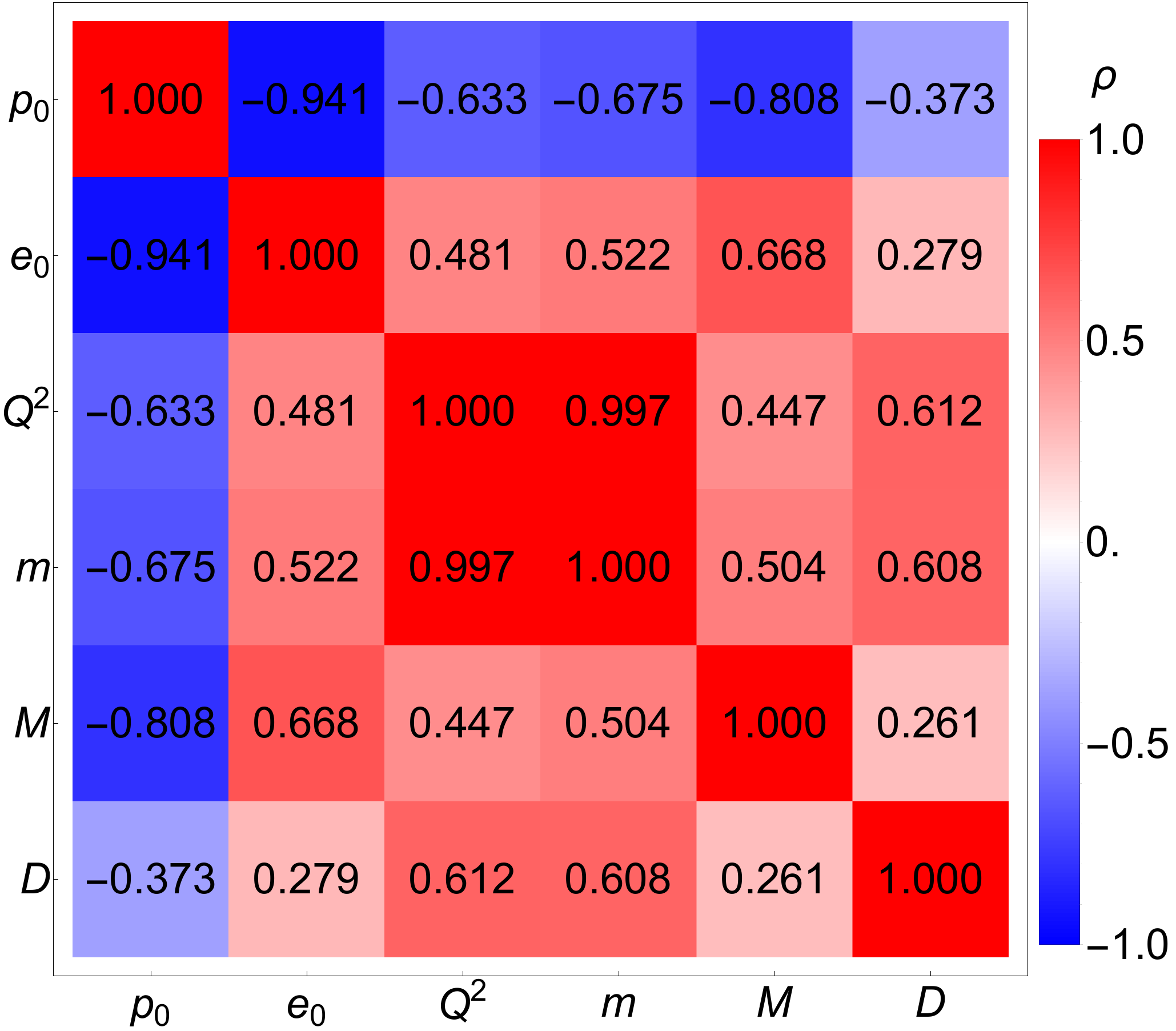}}
	\caption{Correlation matrix of the six intrinsic parameters of the EMRI model, obtained by inverting the Fisher information matrix for a one-year observation.}
	\label{corr}
\end{figure}

Whereas the mismatch fixes the threshold of distinguishability, it does not by itself yield an uncertainty on $Q^2$. We therefore turn to the FIM, which under the linear-signal approximation bounds the parameter covariance through the Cram\'er--Rao inequality and becomes exact in the high signal-to-noise limit \cite{Vallisneri:2008}. Its elements are
\bqn\lb{fim}
\Gamma_{ij} = \left\langle \frac{\partial h}{\partial \theta_i} \bigg| \frac{\partial h}{\partial \theta_j} \right\rangle,
\eqn 
where $\partial h/\partial\theta_i$ is the derivative of the waveform with respect to the $i$-th source parameter and the inner product is that of Eq.~\eqref{inner}. Geometrically, the Fisher matrix endows the parameter space with a metric: the larger the noise-weighted derivative $\partial h/\partial\theta_i$, the smaller the variance with which $\theta_i$ can be estimated. Inverting the Fisher matrix yields the covariance matrix
\bqn\lb{cov}
\Sigma_{ij} = (\Gamma^{-1})_{ij}.
\eqn
Its diagonal entries determine the one-sigma uncertainty of each parameter,
\bqn\lb{sigma}
\sigma(\theta_i) = \sqrt{\Sigma_{ii}}.
\eqn
For a one-year observation of the representative EMRI system, the uncertainty in the charge parameter evaluates to 
\bqn\lb{sigmasq}
\sigma (Q^2) = 0.000029.
\eqn
To gauge how strongly $Q^2$ is entangled with the remaining parameters, we also compute the correlation coefficients
\bqn\lb{corrdef}
c ( \theta_i, \theta_j ) = \frac{\Sigma_{ij}}{\sqrt{\Sigma_{ii} \Sigma_{jj}}}.
\eqn
The results are shown in Fig.~\ref{corr}.

Figure~\ref{corr} displays the correlation matrix of the six intrinsic parameters, with entries normalized to the interval $[-1,1]$: unity marks perfect correlation, $-1$ perfect anticorrelation, and zero statistical independence. The diagonal elements equal unity by construction, while each off-diagonal entry measures the degeneracy between the corresponding pair. The most striking entry is the near-perfect correlation $c(Q^2,m)=0.997$ between the charge and the secondary mass, whose origin is transparent within the quadrupole model: both quantities shape the waveform chiefly through its phase, the secondary mass through the radiation-reaction timescale that sets the inspiral rate and $Q^2$ through the next-to-leading-order corrections to the orbital frequencies and fluxes. Because the overlap is insensitive to an overall amplitude rescaling, the two phase-channel effects are encoded in the signal in an almost indistinguishable way, so an error in $m$ propagates strongly into the estimate of $Q^2$. Elsewhere in the matrix, the semi-latus rectum is strongly anticorrelated with the eccentricity, $c(p_0,e_0)=-0.941$, and with the central mass, $c(p_0,M)=-0.808$, reflecting how these parameters jointly set the orbital frequencies and the harmonic content of the signal. The charge itself shows only moderate couplings to the remaining parameters, at the level $|c|\simeq0.45$--$0.63$. Consistent with this structure, the marginal one-sigma error $\sigma(Q^2)=0.000029$ already absorbs the penalty imposed by the $Q^2$--$m$ degeneracy.

\section{Conclusions and discussions}
\label{sec6}
\renewcommand{\theequation}{6.\arabic{equation}} 
\setcounter{equation}{0}

In this work, we have investigated the potential of EMRIs to probe the static Sen black hole, a static, spherically symmetric charged solution arising from the low-energy effective action of heterotic string theory. The deviation from the Schwarzschild spacetime is characterized by a single charge parameter $Q$. We have derived the bound equatorial geodesics and their fundamental orbital frequencies, calculated the leading-order quadrupole gravitational-wave fluxes, and studied the resulting radiation-reaction-driven orbital evolution. Based on these results, we have constructed AAK waveforms and assessed the measurability of the charge parameter $Q^2$ through mismatch and Fisher information matrix analyses.

Our results demonstrate that the Sen charge produces a distinctive secular imprint on EMRI dynamics and gravitational-wave signals. At the leading post-Newtonian order considered in our calculation, the charge-dependent corrections enter the orbital frequencies and quadrupole fluxes at first post-Newtonian order. For the mildly eccentric orbits investigated here, a nonzero charge lowers both fundamental orbital frequencies at fixed $(p,e)$ and suppresses the gravitational-wave emission. These effects jointly slow down the inspiral: the reduced energy and angular momentum losses lead to a slower orbital evolution, while the lower azimuthal frequency results in a slower accumulation of orbital phase. Consequently, compared with a Schwarzschild inspiral having the same initial orbital parameters, the charged inspiral generally maintains larger values of the semi-latus rectum and eccentricity over most of its evolution, yielding $\delta p>0$ and $\delta e>0$. Its azimuthal phase also accumulates more slowly. As shown in Figs.~\ref{plot-pe-e1} and \ref{plot-pe-e2}, these differences grow as the inspiral proceeds. The resulting accumulated dephasing $\delta\Phi$, presented in Fig.~\ref{plot-dephase}, is positive and increases rapidly with time. This dephasing reaches several hundred radians over approximately $10^4$--$10^5$ orbital cycles. A reversal in the sign of $\delta e$ appears during the final stages of the evolution. Since this occurs close to the separatrix, where the adiabatic approximation becomes increasingly unreliable, this late-time behavior should not be interpreted as a robust physical prediction of the model.

The accumulated orbital dephasing provides the basis for distinguishing the charged Sen spacetime from Schwarzschild through gravitational-wave observations. As illustrated in Figs.~\ref{gravitational-waveforms-e1} and \ref{gravitational-waveforms-e2}, the AAK waveforms are nearly indistinguishable at the beginning of the observation, but develop an increasingly pronounced phase offset over a one-year observation. The offset grows with $Q^2$, indicating that the charge leaves a measurable imprint on the gravitational-wave phase. The more eccentric configuration also exhibits stronger contributions from higher harmonics, providing additional information about the orbital dynamics. This behavior is quantitatively confirmed by the mismatch analysis in Fig.~\ref{mismatch}. The mismatch increases monotonically with $Q^2$, exceeds the adopted distinguishability threshold $\mathcal{M}_c=0.03$ when $Q^2$ reaches a few times $10^{-4}$, and approaches approximately $0.6$ for $Q^2\gtrsim10^{-3}$. Moreover, the mismatch for $e_0=0.2$ is systematically larger than that for $e_0=0.1$ at the same charge, suggesting that moderately eccentric EMRIs can provide enhanced sensitivity to the Sen charge.

To further quantify the parameter-estimation accuracy, we have constructed the FIM for the same source configuration with a SNR of $\rho=10$. The resulting marginalized one-sigma uncertainty is $\sigma(Q^2)\simeq2.9\times10^{-5}$. The mismatch and Fisher analyses therefore provide complementary assessments of the charge measurability: the former identifies the range of $Q^2$ over which the charged and Schwarzschild waveforms become distinguishable, whereas the latter estimates the statistical uncertainty in recovering $Q^2$ within the adopted waveform and parameter-estimation framework. The inferred uncertainty indicates that the charge can, in principle, be constrained at the level of a few parts in $10^5$. We also verified the numerical convergence of the waveform with respect to the harmonic truncation. In particular, the fractional amplitude difference associated with retaining harmonics up to $n_{\rm max}=20$ is approximately $10^{-8}$ (Appendix~\ref{appendix}), indicating that the harmonic truncation error is negligible for the present numerical calculations. This convergence test, however, does not account for systematic errors arising from the underlying waveform approximations.

This work indicates that EMRIs could provide a sensitive probe of the static Sen charge. For the source configurations considered here, a one-year LISA observation can distinguish the charged spacetime from Schwarzschild for $Q^2$ of a few times $10^{-4}$ and yield a marginalized uncertainty of $\sigma(Q^2)\simeq2.9\times10^{-5}$, corresponding to a charge-to-mass ratio of $Q/M\sim5\times10^{-3}$ at the one-sigma level. Since the charge is associated with the dilaton and axion fields of heterotic string theory, such a measurement would offer a dynamical strong-field test of the corresponding string-inspired gravitational framework. This provides a complementary observational channel to black hole shadow, lensing, and quasinormal-mode studies. It is also substantially more restrictive than the electromagnetic constraints obtained from quasi-periodic oscillations, which allow the Sen charge-to-mass ratio to remain at the $O(1)$ level, $Q/M\lesssim\sqrt{2}\approx1.4$ \cite{Boshkayev:2025}.

Several extensions of this work are worth pursuing. Generalizing the central object to a rotating Kerr-Sen black hole would introduce spin as an additional parameter and provide a more realistic setting for studying EMRIs in string-inspired gravity. And extending the analysis to inclined orbits~\cite{Qiao:2024gfb, Dai:2026ujj, Huang:2026nah,Yang:2026crk} would allow us to investigate the effects of the Sen charge on three-dimensional orbital motion and explore additional information carried by the polar dynamics. From the waveform-modeling perspective, calculating gravitational-wave fluxes using black hole perturbation theory~\cite{Pound:2024}, together with a more complete treatment of the self-force~\cite{Poisson:2011, Barack:2019, Barack:2009}, is essential for improving the accuracy of the predicted signals. On the data-analysis side, a Bayesian exploration~\cite{Zi:2026cjb} over a broader range of central-body masses, mass ratios, and orbital parameters would establish how representative the present constraints are and clarify the degeneracies among the source parameters. Finally, investigating the effects of astrophysical environments, such as surrounding matter distributions and accretion disks, will be important for assessing their impact on EMRI dynamics and gravitational-wave signals~\cite{Zhang:2023, Maselli:2022, Zhang:2024, Zi:2025lio, Pan:2021oob, Rahman:2023sof}, as well as the robustness of constraints on the Sen charge. These developments will be important for assessing the full potential of EMRIs as probes of the strong-field predictions of string-inspired gravity.

\begin{acknowledgments}
	This work was supported by the National Key Research and Development Program of China (Grant No.\ 2023YFC2206701), the National Natural Science Foundation of China (Grants No.\ 12475056, No.\ 12247101, and No.\ 12575055), the National Natural Science Foundation of Gansu Province (Grant No.\ 22jR5RA389), and the ``111 Center'' (Grant No.\ B20063). Yu-Peng Zhang was supported by ``Talent Scientific Fund of Lanzhou University''.
\end{acknowledgments}

\appendix

\renewcommand{\theequation}{A.\arabic{equation}}
\setcounter{equation}{0}

\section{Convergence of the Harmonic Series}
\label{appendix}

The gravitational waveform constructed in Eq.~\eqref{hpolar} is formally an infinite superposition of harmonics. In any numerical implementation, the series must be truncated at a finite order $n_{\rm max}$, and the choice of $n_{\rm max}$ introduces a systematic error into the waveform model. It is therefore essential to identify the smallest cutoff at which the discarded harmonics contribute negligibly. The analysis below determines this cutoff through a convergence study of the partial sums.

\begin{figure}[!t]
	\centering
	{\includegraphics[scale =0.25]{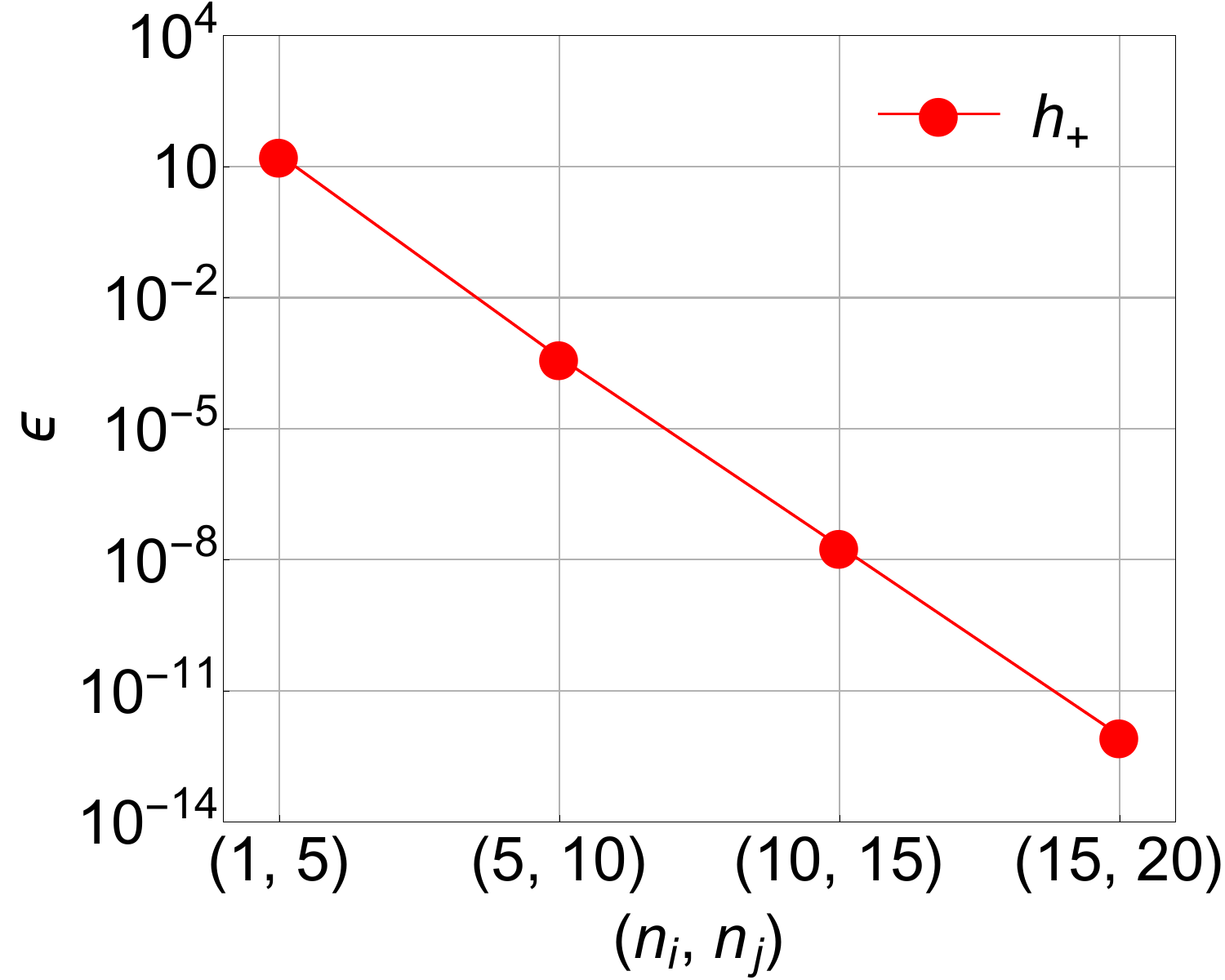}}
	\hspace{5mm}
	{\includegraphics[scale =0.25]{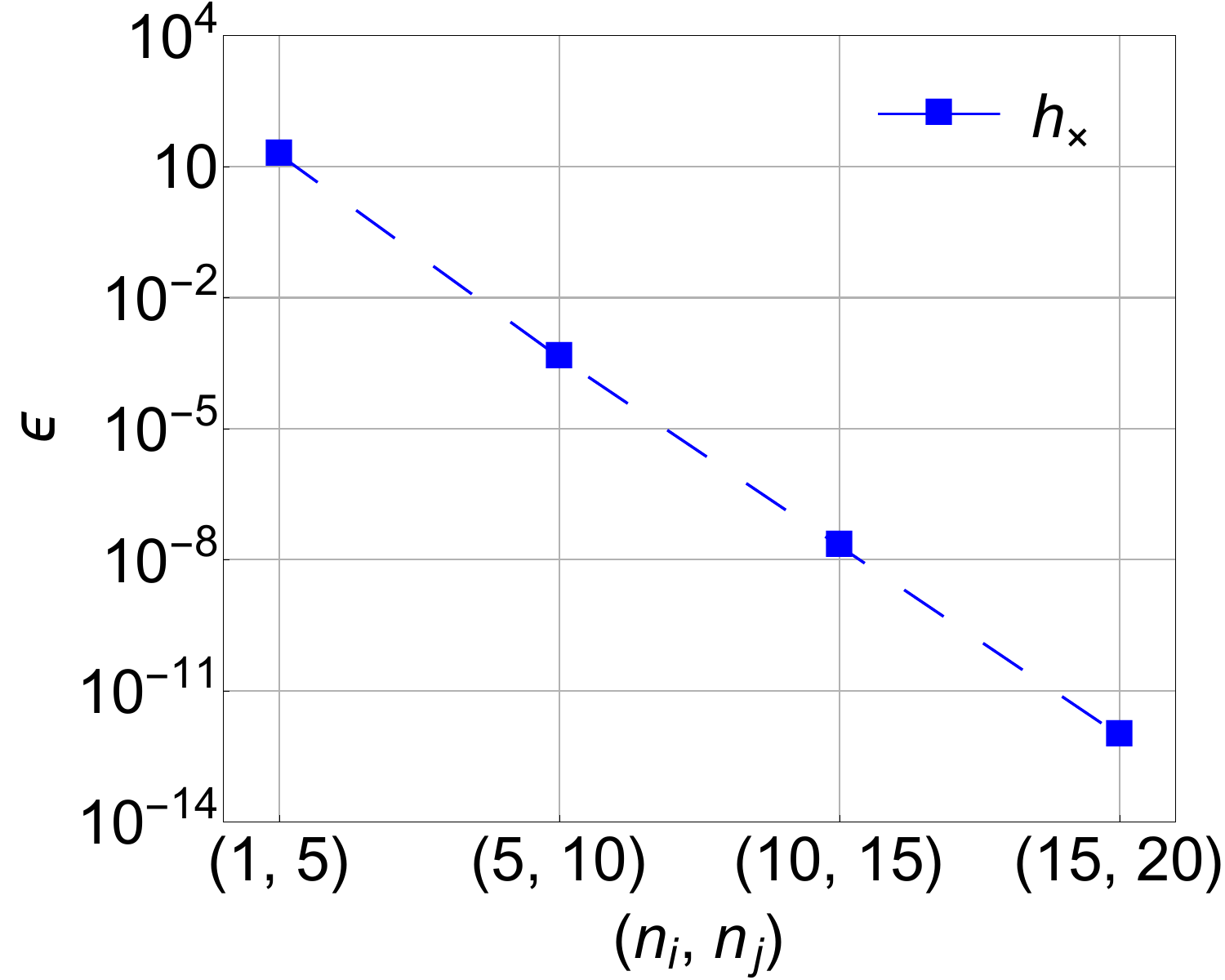}}
	\vspace{2mm}
	{\includegraphics[scale =0.25]{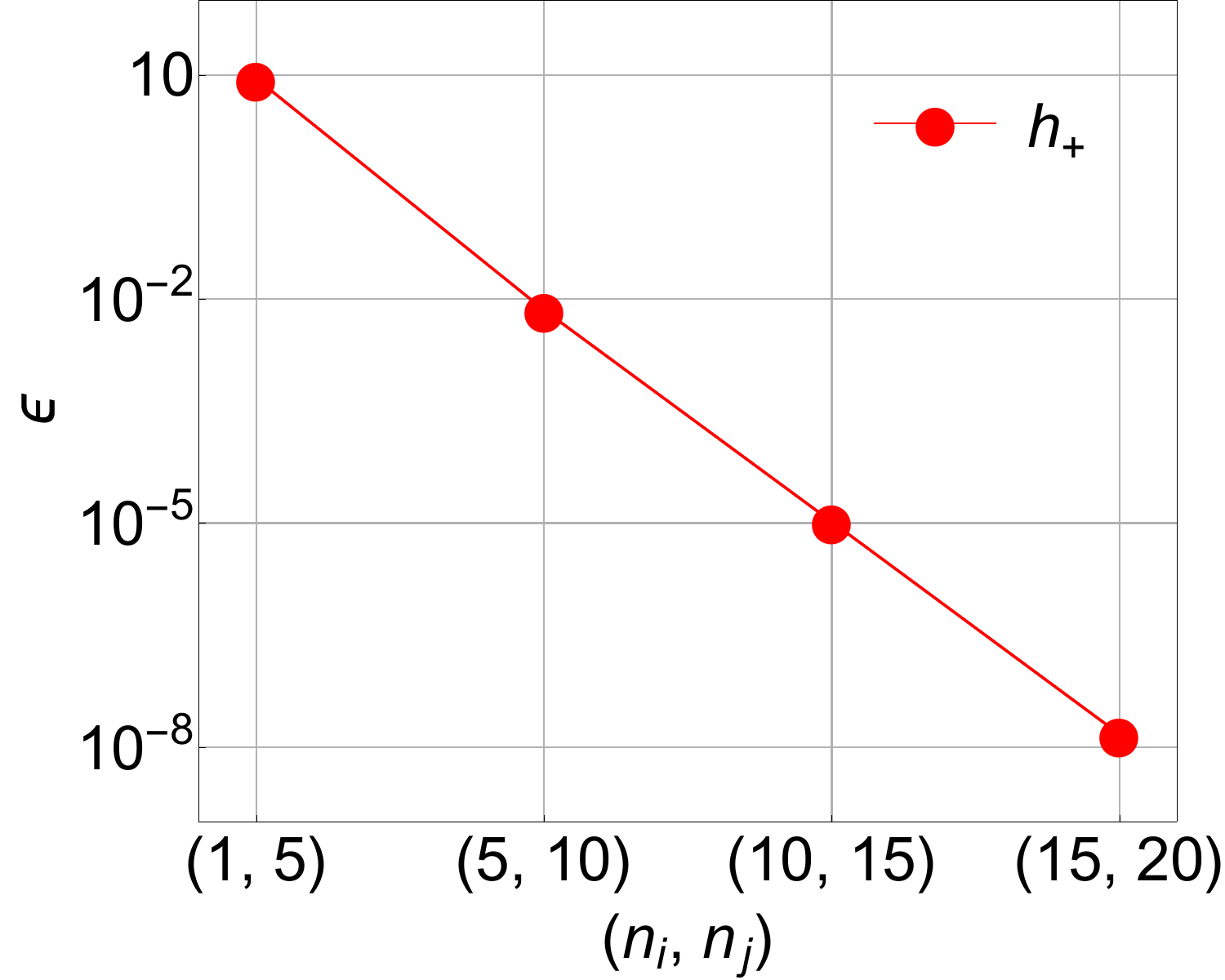}}
	\hspace{5mm}
	{\includegraphics[scale =0.25]{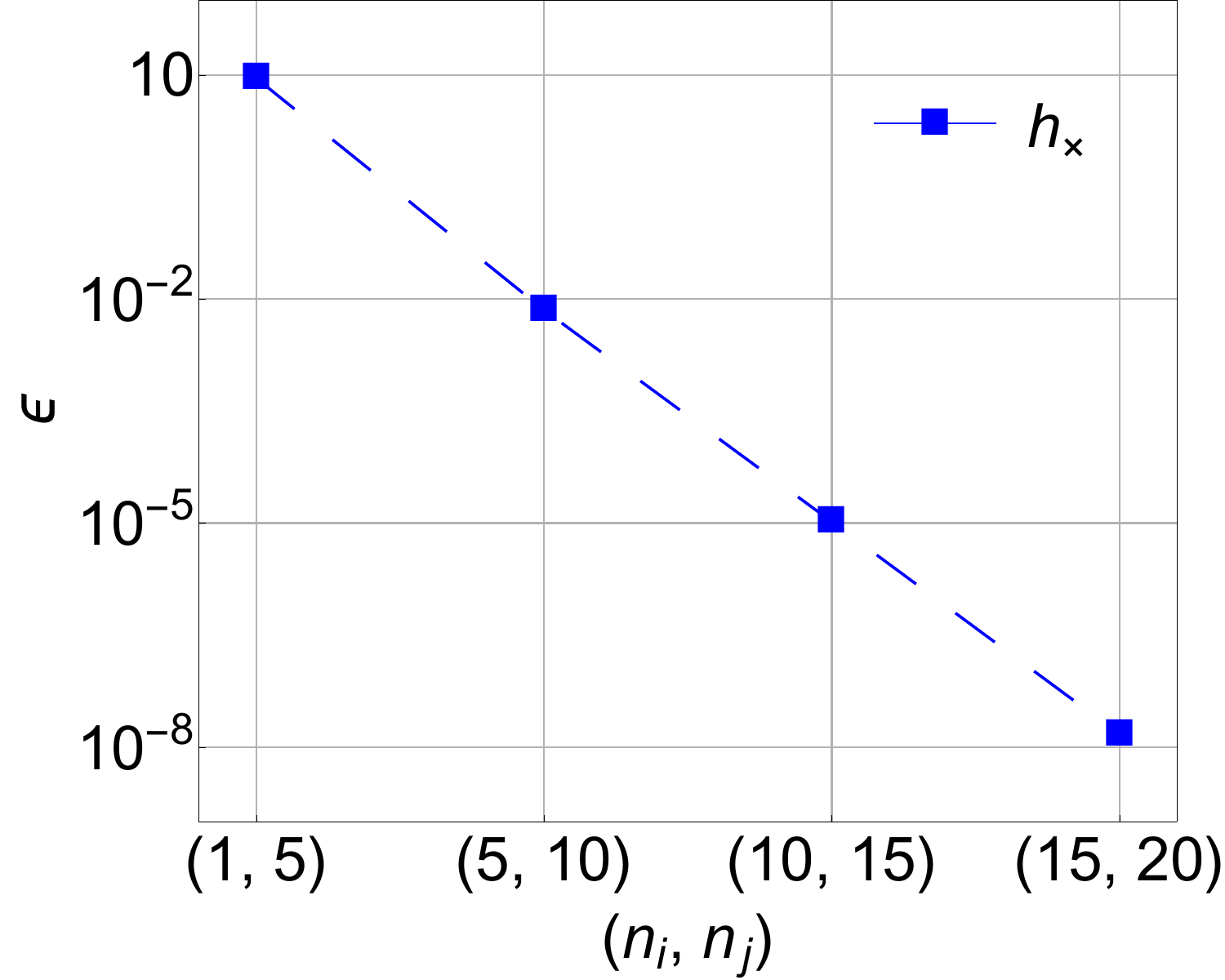}}
	\caption{Convergence of the harmonic series. The relative error $\varepsilon_{+, \times}$ between waveforms truncated at the cutoff pair $(n_i, n_j)$ is shown on a logarithmic scale for the four pairs $(1,5)$, $(5,10)$, $(10,15)$, and $(15,20)$. The top row corresponds to $e_0=0.1$ and the bottom row to $e_0=0.2$; the left and right columns show the plus and cross polarizations, respectively.}
	\label{N}
\end{figure}

To quantify the truncation error, we compare the waveforms reconstructed from two different cutoffs. Let $h_{+,\times}(t,n)$ denote the polarization waveform obtained by summing all harmonics up to and including order $n$. Given a reference cutoff $n_i$ and a test cutoff $n_j > n_i$, the relative error is defined as
\bqn\lb{eps}
\varepsilon_{+, \times}
=
\frac{\sqrt{\displaystyle\sum_{t}
		\left[h_{+, \times}(t, n_j)-h_{+, \times}(t, n_i)
		\right]^2}}{
	\sqrt{\displaystyle\sum_{t}
		\left[h_{+, \times}(t, n_i)
		\right]^2}},
\eqn
where the sum $\sum_t$ runs over the discrete time samples of the numerical waveform. We evaluate $\varepsilon_{+,\times}$ for four successive pairs of cutoffs, $(n_i,n_j)=(1,5)$, $(5,10)$, $(10,15)$, and $(15,20)$. This sequence increases the reference order in increments of five harmonics, ranging from the severely under-resolved one-term case to the fully resolved twenty-term case. The calculation is repeated for both polarizations and for the two representative inspirals of this work, which have initial eccentricities $e_0=0.1$ and $e_0=0.2$, at a representative charge $Q^2 = 0.1$. The results are shown in Fig.~\ref{N}.

Two features stand out in Fig.~\ref{N}. The first is the enormous error at the coarsest cutoff pair, $(1,5)$, which reaches about $19$ for $e_0=0.1$ and about $9$ for $e_0=0.2$. This occurs because the single-term truncation omits the dominant $n=2$ harmonic --- the only mode that survives in the circular limit $e\to0$ --- so the reference waveform $h_{+,\times}(t,1)$ nearly vanishes in the denominator of Eq.~\eqref{eps}. The second feature is the exponential convergence: each additional block of five harmonics lowers $\varepsilon_{+,\times}$ by several orders of magnitude, and the two polarizations yield nearly identical values because the geometric weights in Eqs.~\eqref{Anplus} and \eqref{Ancross} cancel in the ratio defining $\varepsilon_{+,\times}$. The convergence is slower for the more eccentric orbit, for which the effective exponential decay rate is smaller. Consequently, $\varepsilon_{+,\times}$ at $(15,20)$ reaches $9.5\times 10^{-13}$ for $e_0=0.1$ but $1.5\times 10^{-8}$ for $e_0=0.2$, both far below the statistical precision required in Sec.~\ref{sec5}.

The convergence analysis singles out $n_{\rm max}=20$ as the smallest cutoff that reproduces the full waveform to a fractional accuracy of $10^{-8}$. This accuracy is many orders of magnitude below the statistical uncertainties reported in Sec.~\ref{sec5}, so the truncation error is negligible for the parameter-estimation study. We therefore truncate the harmonic sum at twenty terms throughout this paper.

\end{document}